\documentclass{ieeeaccess}
\usepackage{cite}
\usepackage{amsmath,amssymb,amsfonts}
\usepackage{algorithmic}
\usepackage{graphicx}
\usepackage{textcomp}
\usepackage{braket}
\usepackage[normalem]{ulem}
\def\BibTeX{{\rm B\kern-.05em{\sc i\kern-.025em b}\kern-.08em
    T\kern-.1667em\lower.7ex\hbox{E}\kern-.125emX}}
\doi{}
\def\xfigwd{0pt}
\begin{document}

\title{Global driving of superconducting qubits through a shared control line}

\author{\uppercase{Marco Riccardi\authorrefmark{1,*},
Mosè Guerini\authorrefmark{1,*},
Aviv Glezer Moshe\authorrefmark{1,*},
Guido Menichetti\authorrefmark{1},
Trinidad B. Lanta\~no\authorrefmark{1},
Francesco Zanasi\authorrefmark{1},
Francesco Caravelli\authorrefmark{1},
and Daniel Szombati}\authorrefmark{1}}
\address[1]{Planckian srl, I-56127 Pisa, Italy.}
\tfootnote{This research was privately funded by Planckian srl, which develops quantum computing hardware and globally controlled superconducting architectures. All authors were employees of Planckian at the time this research was conducted. M.R.,  G.M. and F.C. are shareholders of Planckian srl.}
\address[*]{These authors contributed equally to this work.}

\markboth
{Author \headeretal: Preparation of Papers for IEEE Transactions on Quantum Engineering}
{Author \headeretal: Preparation of Papers for IEEE Transactions on Quantum Engineering}

\corresp{Corresponding authors: Marco Riccardi (email: mriccardi@planckian.co), Daniel Szombati (email: dszombati@planckian.co).}
% --- revision: running head, replaces the template placeholder set in title_authors_v2.tex ---
\markboth
{Riccardi \headeretal: Global driving of superconducting qubits through a shared control line}
{Riccardi \headeretal: Global driving of superconducting qubits through a shared control line}

\begin{abstract}
Scaling superconducting quantum processors to the million-qubit regime required for fault tolerance is obstructed by a ``wiring bottleneck'': each qubit is conventionally controlled through a dedicated coaxial line, making the cryogenic and electronic overhead grow linearly with system size. Several proposed architectures circumvent this scaling by routing microwave control through a shared global drive line that couples to many qubits at once. Here, we report the electromagnetic simulation and experimental characterization of an on-chip global drive line, split into two equal branches and coupled to two superconducting transmon qubits, which we excite simultaneously with a single shared signal. Using randomized benchmarking and interleaved benchmarking of a Hadamard gate, we compare gate performance on the shared line against a conventional local drive line on the same chip and find that the global line performs as well as or better than the local lines. We also use the shared line to demonstrate parallel execution of single-qubit gates on two qubits using a single drive tone. These results validate the drive-line component on which several proposed global quantum computing architectures rely, and show that sharing the line does not compromise signal integrity or gate fidelity.
\end{abstract}


\titlepgskip=-15pt

\maketitle

\section{Introduction}
Superconducting circuits~\cite{Blais2021, Gao2021, Bravyi2022, Koch2007} have emerged as a leading platform for quantum computing, owing to the maturity of their fabrication processes~\cite{Mayer2025, Rosenberg2017, VanDamme2024} and the tunability of their circuit parameters~\cite{Hutchings2017, Niskanen2007, Mundada2019}. Simple quantum algorithms~\cite{Corcoles2021, DiCarlo2010} and error-correction schemes~\cite{Reed2012, Zhao2022} have been demonstrated, and the field is now pushing beyond the NISQ era toward error correction and utility~\cite{AbuGhanem2025, Eisert2025, Huang2025}. Realizing this promise, however, requires scaling current devices from the few hundred physical qubits available today~\cite{AbuGhanem2025} to the roughly $10^6$ needed for fault-tolerant operation~\cite{Fowler2012} — a leap that introduces unresolved engineering challenges across cryogenics, electronics, fabrication, and packaging~\cite{Croot2025, Mohseni2024}. A central obstacle is the so-called wiring bottleneck: in current architectures, each qubit is driven through a dedicated coaxial line -- a local line -- that carries the microwave signal used to implement quantum gates~\cite{Krantz2019}. The number of drive lines therefore grows linearly with the number of qubits: a million-qubit processor would demand a million coaxial lines, with prohibitive consequences for power consumption, heat load, and the footprint of the control electronics~\cite{Bardin2020}, to say nothing of the economics. Several proposals address this bottleneck by employing either multiplexing or global control lines. In the former, a single coaxial line is used to deliver several microwave drive tones to the superconducting chip, where each tone is then routed to its target qubit by a series of electronic filters and switches~\cite{Shi2023, Paghi2025, Takeuchi2024} or careful pulse shaping~\cite{Matsuda2026, Zhao2024}. Overall, this added hardware overhead translates into a larger calibration parameter space that both increases the system's complexity and reduces its ease of use. Alternatively, instead of having one drive tone per qubit, one can employ a single signal to drive multiple qubits by modulating the qubit frequencies to bring them into resonance with the drive field~\cite{Li2021, Zhao2023}. This approach requires much simpler control electronics since only one drive signal has to be generated, but it exacerbates frequency crowding as the qubit frequencies collide during the computation. Interestingly, this issue can be alleviated by employing same-frequency qubits together with dedicated room-temperature equipment to broadcast the drive signal to the individual qubits~\cite{Asaad2016}. While promising, this approach again requires the development of ad hoc hardware and does not fully tackle the wiring bottleneck, as each qubit still needs one dedicated line that connects it to the room-temperature electronics.

Global control replaces local lines with global lines that couple to multiple resonant qubits at once~\cite{Cioni2026, Menta2025, Menta2026, Riccardi2026}, as shown in Fig.~\ref{fig1}. This approach brings together the benefits of both multiplexing, i.e. reduced wiring, and same-frequency qubits, i.e. mitigated frequency crowding. In these architectures the qubits coupled to a shared global line have the same resonant frequency, and therefore all naturally couple to the signal in the line without needing additional electronics. As noted above, shared control sources have already been used before, albeit with different goals and different hardware. For example, Asaad \emph{et al.}~\cite{Asaad2016} control two same-frequency transmons from a common set of sources through a room-temperature vector switch matrix that broadcasts tailored pulses to each qubit; frequency crowding is avoided by construction, but each qubit keeps a dedicated drive line into the cryostat, so the saving is in control electronics rather than in wiring, and the aim is independent control of each qubit. Matsuda \emph{et al.}~\cite{Matsuda2026} share one source between three fixed-frequency transmons at distinct, closely spaced frequencies by splitting the signal with a power divider, and shape the pulses so that their spectrum has nulls at the non-target frequencies; the global line is then a frequency-multiplexed addressing bus whose design goal is selectivity, and the number of qubits per line is set by the spectral resolution of the pulses. In globally-controlled architectures, instead, the global line is an on-chip, passive, branched feed designed to deliver the same signal to same-frequency qubits, so that one pulse implements the same operation on all of them. We stress that these approaches are complementary: selective addressing and global driving can coexist in one processor.

In this study, we focus on global control and compare the gate fidelity of a global drive line with that of a conventional local line on the same device using electromagnetic simulations, as well as measurements involving both randomized and interleaved benchmarking. Realizing this scheme imposes two engineering requirements on every set of qubits that shares a global line: (i) equal coupling to the drive line, and (ii) identical $0$--$1$ transition frequencies. We address (i) by targeting equal coupling by design, and reproduce condition (ii) by tuning each qubit's frequency through a dedicated flux line. Finite-element-method (FEM) simulations are used to study field propagation along the line, and Rabi experiments acquired with multiplexed readout confirm that a single shared tone simultaneously excites both qubits. Randomized benchmarking is used to compare the fidelity of the global line against a conventional local drive line on the same chip, showing that the shared drive leads to an improvement in gate fidelities compared with a local line. We finally extract the fidelity of a Hadamard gate performed through the global and local lines using interleaved benchmarking, obtaining in both cases a fidelity of about 99\%.The global line is characterized on three devices on two chips; the parallel benchmarking is performed on one of them.

We stress that this work characterizes a hardware component of global architectures, namely the global drive line, and not the architecture itself. Within that scope, the results show that sharing the drive line can improve gate fidelity, and they quantify the coupling uniformity that remains to be engineered.

\section{Results}

\subsection{Device description}
We show results from three devices on two different chips. The first chip hosts the main device, while the two devices on the second chip are discussed in the Supplementary Material. Figure~\ref{fig1}(a) shows the main device, consisting of a linear chain of three qubits Q1-Q2-Q3 and two tunable couplers, TC1 and TC2, which tune the Q1-Q2 and Q2-Q3 interactions, respectively. Each qubit and coupler has its own drive and flux line to enable state manipulation and selective frequency control. The global line is split, shortly after the launchpad, into two branches of equal length that reach Q1 and Q3. Each qubit and coupler is dispersively coupled to its own $\lambda/4$ readout resonator resonating at $\omega_r$~\cite{Goppl2008}, allowing independent state measurement through heterodyne detection~\cite{Krantz2019, Marki2010}. All structures are fabricated in aluminum on a high-resistivity silicon substrate, where all control lines and resonators are implemented as standard coplanar waveguides~\cite{Pozar2012}. A summary of all relevant device parameters, including capacitances, frequencies, coherence metrics and readout fidelities, is provided in Table~\ref{tab1}, while our complete measurement setup is described in the Supplementary Material.

\begin{figure*}[h]
\centering
\includegraphics[width=1.0\textwidth]{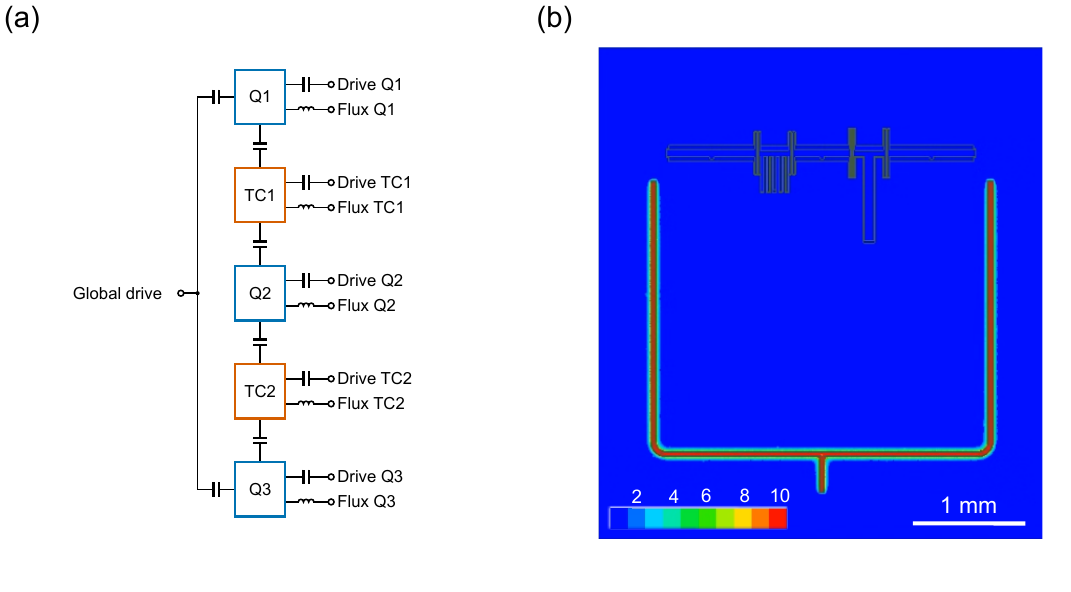}
\caption{\textbf{(a)} Circuit diagram of the main device under study, consisting of three transmon qubits Q1, Q2 and Q3 with two tunable couplers TC1 and TC2. Each qubit and coupler has its own local drive and flux line. A global drive line is coupled to Q1 and Q3. \textbf{(b)} Distribution of the simulated electric field magnitude of a drive signal at $\omega / (2 \pi) = 3.698$ GHz along the global line (arbitrary units). The qubits' profile is visible at the ends of the line.}
\label{fig1}
\end{figure*}

\begin{table*}[t]
\centering
\caption{Device parameters. Values in parentheses denote the frequency at which the parameter is measured ($USS$: upper sweet spot, $LSS$: lower sweet spot, $OP$: operating point). $\alpha$ denotes the qubit anharmonicity (signed; all qubits are in the transmon regime with negative $\alpha$), T$_1$ the energy relaxation time and T$_2^*$ the Ramsey dephasing time. F$_{RO}$ is the single-shot assignment fidelity, F$_{RO} = 1 - [P(1|0)+P(0|1)]/2$, measured at the same operating point as the data shown in the figures and without a quantum-limited amplifier. C$_{G}$ is the simulated capacitance between the qubit and the global drive line and C$_{\Sigma}$ the total qubit capacitance.}
%\begin{ruledtabular}
\begin{tabular}{rccccc}
 & \textrm{Q1} & \textrm{TC1} & \textrm{Q2} & \textrm{TC2} & \textrm{Q3} \\

$\omega_{USS}/(2\pi)$ (GHz) & 3.867 & - & 4.023 & - & 3.906 \\
$\omega_{LSS}/(2\pi)$ (GHz) & 2.5 & - & 2.42 & - & - \\
$\omega_{OP}/(2\pi)$ (GHz) & 3.699 & 5.43 & 2.42 & 5.43 & 3.698 \\
$\alpha/(2\pi)$ (MHz)       & -210 & -74 & -192 & -82 & -203 \\
$\omega_r/(2\pi)$ (GHz)     & 7.212 & 7.343 & 7.496 & 7.643 & 7.810 \\
T$_1$ ($\mu$s)              & 6.98 (OP) & 1.47 (OP) & 82.2 (OP) & 1.36 (OP) & 6.75 (OP) \\
T$_2^*$ ($\mu$s)            & 2.56 (OP) & 0.50 (OP) & 11.7 (USS) & 0.45 (OP) & 1.63 (OP) \\
F$_{RO}$ (\%) & 80.29 & - & 83.46 & - & 77.46 \\
\\
C$_G$ (aF)                & 74.03 & 33.5 & 25.49 & 55.14 & 72.22 \\
C$_{\Sigma}$ (fF)         & 111.41 & 251.34 & 118.92 & 250.26 & 116.22 \\
\end{tabular}
%\end{ruledtabular}
\label{tab1}
\end{table*}

To simplify the analysis, we test the effects of the global line on Q1 and Q3 when these are decoupled from all other qubits in the system. To this end, the qubits and couplers are biased at their operating frequencies $\omega_q / (2 \pi) \simeq 3.70$ GHz for Q1 and Q3 and $\omega_{tc} / (2 \pi) \simeq 5.43$ GHz for TC1 and TC2. As we show in the Supplementary Material, the value of $\omega_{tc}$ is chosen to suppress the exchange interaction between pairs of neighboring qubits, i.e. Q1-Q2 and Q2-Q3. This way, we expect the long-range coupling between Q1 and Q3 to be strongly suppressed as well. To further decouple the two qubits, Q2 is biased at its lower sweet spot at 2.42 GHz. In this configuration, we measure a residual exchange interaction between Q1 and Q3 of $(0.55 \pm 0.01)$~MHz, as shown in the Supplementary Material.

\subsection{Driving through the global line}
\label{sec:rabi_global}
We start our analysis by computing the simulated coupling of the global line to Q1 and Q3. Neglecting small corrections arising from zero-point charge fluctuations, this coupling is expressed by $\text{C}_G / \text{C}_{\Sigma} \cdot V$, where $\text{C}_G$ is the capacitance between the qubit and the global line, $\text{C}_{\Sigma}$ the total qubit capacitance and $V$ the voltage at the end of the line~\cite{Krantz2019, Blais2021}. To this end, Fig.~\ref{fig1}(b) shows the electric field distribution along the global drive line when this is excited with a time-harmonic signal oscillating at $\omega_q / (2 \pi) = 3.698$ GHz, computed with Ansys HFSS. The field travels from the input port down the waveguide, splits into two branches and is reflected at each end of the drive line, as imposed by the open-circuit boundary condition at those points. Since the two branches have the same length, the voltage at each end of the line is the same, and the ratio of Rabi frequencies $\theta_i/\theta_j$ of qubits $i$ and $j$ is then fully determined by $\text{C}_G^i/\text{C}_G^j \cdot \text{C}_{\Sigma}^j/\text{C}_{\Sigma}^i$, where $\text{C}_{G (\Sigma)}^i$ is the drive (qubit) capacitance of qubit $i$ reported in Table~\ref{tab1}. These capacitances, computed with Ansys Q3D, should lead to $\theta_{1} > \theta_{3}$; in particular we expect $\theta_{1} / \theta_{3} = 1.070$. We point out that, while the coupling capacitances of Q2 and the couplers to the global line are of a similar magnitude, we don't expect these elements to couple to a signal at $\omega_q$ on the global line since they are highly detuned.

\begin{figure*}[]
\centering
\includegraphics[width=1.0\textwidth]{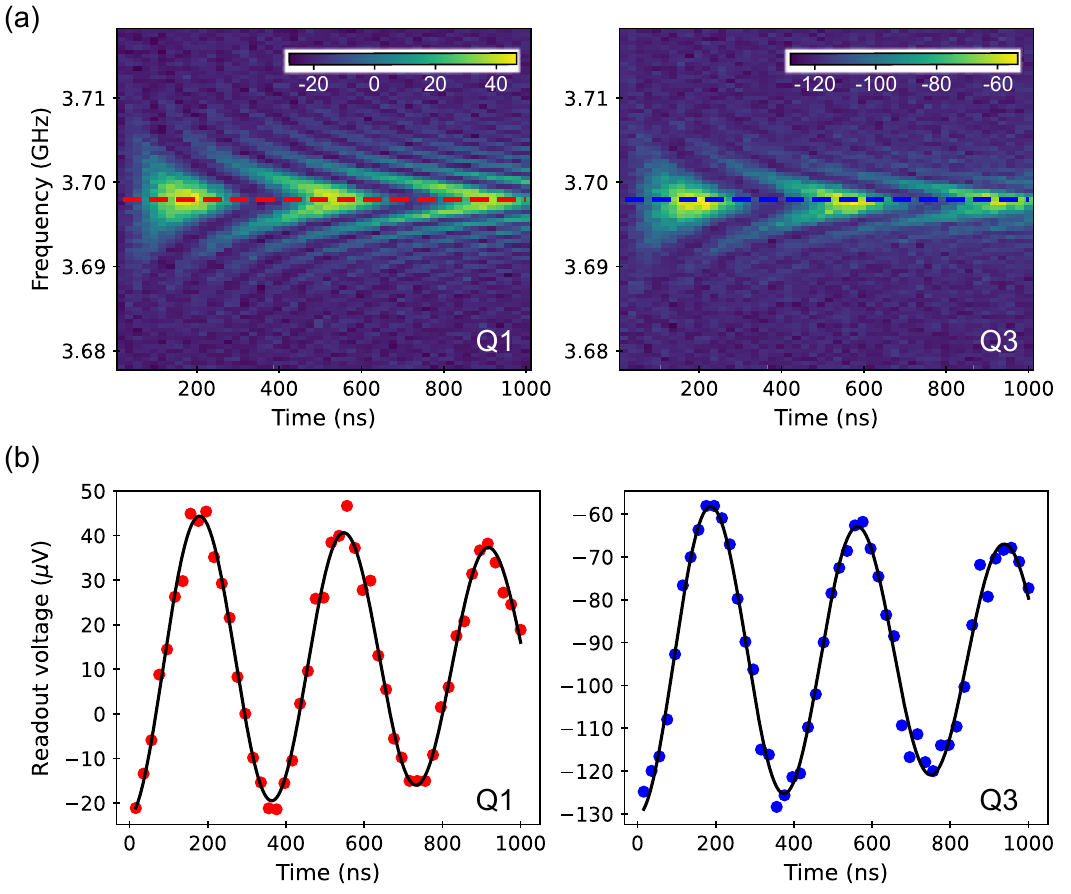}
\caption{Simultaneous coherent excitation of Q1 (left) and Q3 (right) through the global drive line. \textbf{(a)} Readout voltage (units of $\mu$V) in the rotated IQ plane as a function of the frequency and length of the applied drive pulse. \textbf{(b)} Readout voltage oscillations at the drive frequency 3.6988 GHz marked in (a). Points represent the experimental data, while the black solid line is the fit to the data.}
\label{fig2}
\end{figure*}

To validate our predictions, we measure the Rabi frequencies of both qubits driven through the global line. After tuning the system to the operating point, we apply a drive pulse of fixed amplitude and variable length and frequency to the global line and read out the resulting qubit populations via multiplexed dispersive measurement~\cite{Chen2012, Jerger2011}. Figure~\ref{fig2}(a) shows the downconverted readout voltages, which track the qubit populations. The periodic modulation visible in both panels is consistent with Rabi oscillations of Q1 and Q3 driven by the shared global tone.
We fit a decaying cosine function to the time-domain data highlighted in Fig.~\ref{fig2}(b), yielding Rabi frequencies $\theta_{1} = 2.708 \pm 0.010$ MHz and $\theta_{3} = 2.664 \pm 0.012$ MHz. Dividing $\theta_{1}$ by $\theta_{3}$ yields $1.017 \pm 0.006$, in qualitative agreement with the value of 1.070 predicted from the capacitive couplings. This 5\% difference from the expected Rabi ratio likely stems from packaging or local defects that modify the electromagnetic environment around the qubits and are not considered in our FEM simulations. Importantly, this deviation can be compensated by pulse-optimization techniques ~\cite{Aiudi2026}, and therefore does not represent a fundamental limitation for implementing global control schemes.

We close this section by stressing that the data shown in Fig.~\ref{fig2} were acquired using multiplexed readout, i.e. both qubits were measured simultaneously after their interaction with the drive signal. This demonstrates the simultaneous excitation of the qubits using a single shared drive tone, which is the operating principle of the global architectures of Refs.~~\cite{Cioni2026, Menta2025, Menta2026}. In the remainder of this article, we turn our attention to the execution of parallel single-qubit operations using the global drive line. While this demonstration alone does not prove the correct functioning of global control architectures, it provides experimental validation of one of their key ingredients, namely the global drive line.

\subsection{Benchmarking the global line against a local line}
\begin{figure*}[]
\centering
\includegraphics[width=1\textwidth]{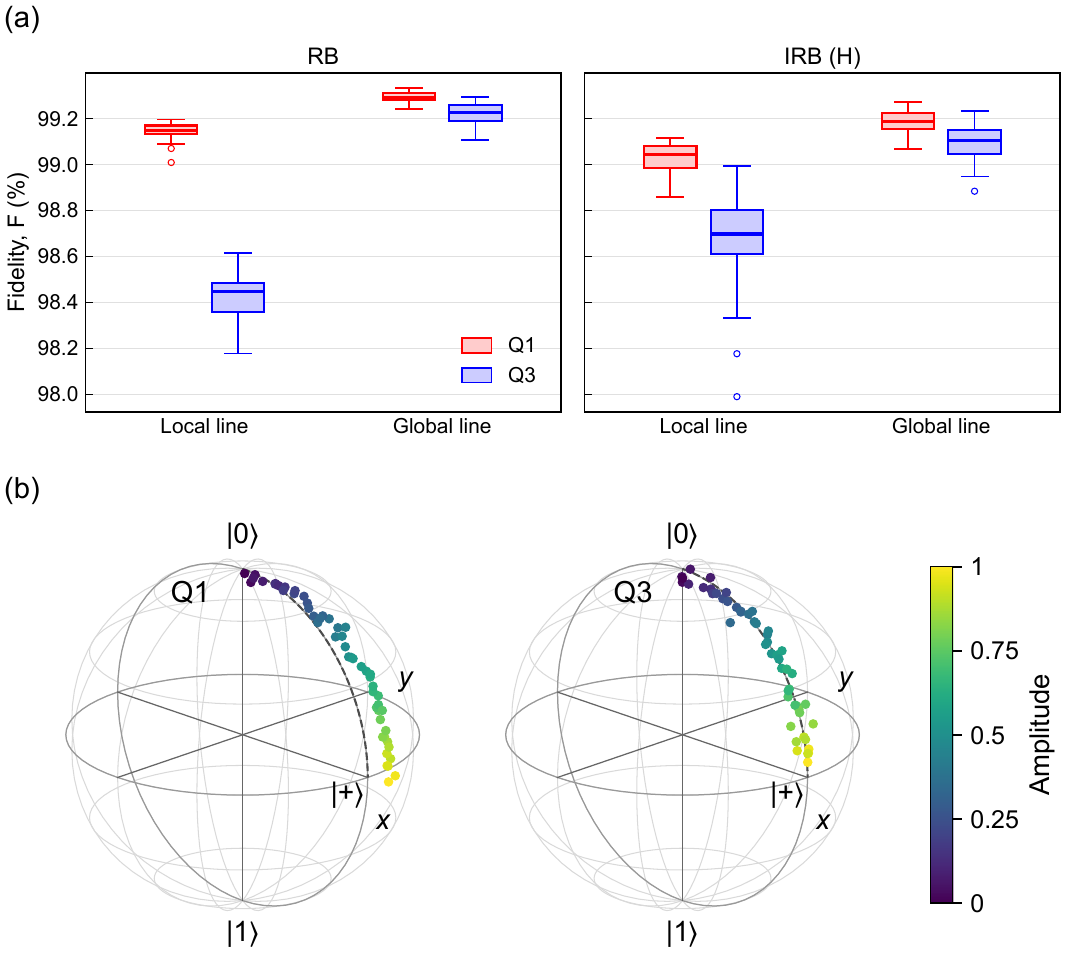}
\caption{\textbf{(a)} RB (left) and IRB (right) fidelities over 50 benchmarking experiments with both the local and global drive lines. Boxes span the 25th–75th percentiles, with the median marked; whiskers extend to the most extreme run within 1.5 times the height of the box, and open circles show runs beyond. \textbf{(b)} Parallel execution of an H gate on Q1 and Q3 through the global line. The time evolution of the Bloch vectors is followed by performing multiplexed tomography for 51 different amplitude points of a 64-ns excitation pulse.}
\label{fig3}
\end{figure*}

Having demonstrated that the global line drives coherent Rabi oscillations, we next compare its gate performance against the local drive lines. We again bias the system at the operating point and calibrate the amplitude of a 64-ns $\pi$-pulse on Q1 and Q3 using their local lines and DRAG optimization ~\cite{Motzoi2009}. We then use this calibration to perform randomized benchmarking (RB) and interleaved randomized benchmarking (IRB) on the qubits using their local drive lines ~\cite{Chow2009, Knill2008, Magesan2012, Hashim2025}. While performing the benchmarking protocol on one qubit, the other sits at the operating point and stays in $\ket{0}$ throughout the whole experiment (see Section IV of the Supplementary Material for a discussion of drive crosstalk). RB is first used to extract the average Clifford gate fidelity $F_C$, while IRB is used to compute the average fidelity of a Hadamard gate (H). The two protocols are performed sequentially: each random Clifford sequence is applied twice, once as it is for RB and once with interleaved H gates for IRB. The sequence length is varied from 1 to 256 Clifford gates -- corresponding to a maximum sequence length of 16.4 $\mu$s for RB and 32.8 $\mu$s for IRB -- and the whole protocol is repeated 50 times in a long measurement sequence with automatic qubit recalibration between consecutive benchmarking experiments. During a single experiment, 5000 random Clifford sequences were performed at each circuit depth. The fidelities from each run are then averaged and plotted in Fig.~\ref{fig3}(a) on the left. The measured RB fidelities $F_C$ are $(99.15 \pm 0.03)\%$ for Q1 and $(98.42 \pm 0.10)\%$ for Q3, while the average H fidelity extracted from IRB is $(99.02 \pm 0.07)\%$ for Q1 and $(98.69 \pm 0.19)\%$ for Q3.

We then repeat the same calibration and benchmarking experiment using the global drive line. Our goal is twofold. First, we compare the performance of the global line with that of a local line on the same qubit. Second, we study the gate performance of the global line on the two qubits that it drives simultaneously. To this end, we first calibrate the amplitudes of a 64-ns $\pi$-pulse on Q1 and Q3 using the global line; these amplitudes are slightly different since $\theta_1 \neq \theta_3$. We then perform RB and IRB through the global line twice: once using the calibrated amplitude on Q1 and once using the one for Q3. In both cases, multiplexed readout is used to simultaneously read the state of the two qubits. The results using the calibrated amplitude for Q3 are shown in Fig.~\ref{fig3}, while those using the calibration for Q1 are discussed in the Supplementary Material. Using the global line and the calibration of Q3, the measured RB fidelities are $(99.29 \pm 0.02)\%$ for Q1 and $(99.22 \pm 0.05)\%$ for Q3, while the average H fidelity extracted from IRB is $(99.19 \pm 0.05)\%$ for Q1 and $(99.09 \pm 0.08)\%$ for Q3. In particular, with this calibration, the fidelities measured with the global line are higher than those measured through the local lines for both qubits and both protocols. For RB on Q3, the global line roughly halves the average error per Clifford ($1 - F_C$), from $15.8 \times 10^{-3}$ with the local line to $7.8 \times 10^{-3}$. Similar improvements occur across all the four combinations studied here (RB or IRB on either Q1 or Q3) and are statistically significant in all cases. The improvement is therefore reproducible and represents a measurable advantage of the global line over the local one. We discuss in the section below and in the Supplementary Material the possible reasons for this enhancement, which we attribute to the suppression of drive crosstalk between the two resonant qubits.

We conclude by noting that the fidelities measured for Q1 are consistently higher than those for Q3, even though the Q3 calibration was used for the experiment. This is consistent with the T$_2^*$ data provided in Table~\ref{tab1}, which show a longer dephasing time for Q1. However, the effects of the shared amplitude calibration are clearly visible in Fig.~\ref{fig3}(b), where we show the Bloch vectors of Q1 and Q3 as the amplitude of an H-gate pulse applied through the global line is increased to its calibrated value. While the Bloch vector of Q3 smoothly evolves from $\ket{0}$ to $\ket{+}$ on the $xz$ plane, that of Q1 departs from the plane and slightly overshoots $\ket{+}$. The observed dephasing is likely generated by the detuning between the drive signal (calibrated for Q3) and Q1 -- about 1~MHz -- while the overshoot along $z$ is expected since C$_G^1 >$ C$_G^3$. Although these effects are masked in the benchmarking measurements by the longer coherence of Q1, they represent a limitation for one-shot gate execution through the global drive line, as we further discuss below.

\section{Discussion and outlook}
\label{sec:discussion}

We have characterized an on-chip global drive line coupled to two superconducting qubits. We have established that a single split microwave line delivers the same signal to both qubits simultaneously, as shown by multiplexed readout of their Rabi oscillations in Fig.~\ref{fig2}. On the main device, the couplings of the qubits to the global line are predicted by FEM simulations within a few percent and can in principle be engineered to any required value. If needed, pulse-optimization techniques can compensate for device variability to achieve uniform Rabi couplings~\cite{Aiudi2026}.

The measured single-qubit gate fidelities are lower than the state-of-the-art values in similar systems, which are usually above 99.9\%~\cite{AbuGhanem2025}. This is due to the limited coherence of our qubits, which is shorter than the longest Clifford sequences employed in the experiments. Moreover, the residual exchange coupling between Q1 and Q3 likely limits the measured fidelities as well. However, our goal here was to compare the operation fidelity of the global and local line. To this respect, the fidelities measured with the global line are, on average, 0.38\% higher than those measured with the local lines. We posit that the global line helps mitigate drive crosstalk, which is particularly important in this system as the qubits are resonant with each other (see Section IV of the Supplementary Material). For example, when driving Q1 with its local line, Q3, initially in the ground state, can be partially excited by Q1 line or by absorbing some excitation from Q1 through their residual coupling~\cite{Aggarwal2026}. In a benchmarking experiment, this reduces the excitation fidelity of Q1 and hence its gate fidelity. On the other hand, when exciting Q1 through the global line this noise channel is suppressed since both qubits receive the same drive signal and follow the same trajectory, so that excitation transfer between them is suppressed. This interpretation is supported by the fact that the standard deviation of the fidelities measured with the local lines is, on average, larger than the one measured through the global line; 0.10\% versus 0.05\%. Overall, this suggests that the global line is more resilient against noise.

Despite its advantages, the present demonstration also highlights the main limitation of a global line: the need to employ a single drive pulse calibration (e.g. amplitude, length and DRAG coefficients) for multiple qubits. As stated in the introduction, this requires the qubits to have the same resonant frequency and coupling to the global line. The former condition is obtained here using one flux line per qubit. The results therefore validate the drive-line component of the architectures proposed in Refs.~\cite{Cioni2026, Menta2025, Menta2026}, not the architectures themselves. Moving to fixed-frequency qubits would remove the flux lines and simplify the control wiring, but this can be done only if the qubit frequency-targeting error during fabrication is below 2\%, such that a global line can still address all the qubits~\cite{Aiudi2026}. Electrical and thermal junction post-processing techniques now promise to yield similar fabrication precision~\cite{Hertzberg2021, Pappas2024, Krizan2026}, and this requirement is therefore not a fundamental obstacle to realizing global control architectures. As for the latter condition, although equal Rabi couplings are almost achieved on this device, the remaining 1.7\% difference is enough to yield different final states after the execution of a global gate, as shown in Fig. ~\ref{fig3}(b). Given the  agreement between the measured Rabi frequencies and their design values, this issue can be addressed by targeting C$_G^1 =$ C$_G^3$ in future designs. Nonetheless, the results in Fig.~\ref{fig3}(b) provide a demonstration of parallel gate operation on multiple qubits using a shared on-chip line, validating the concept of global drive for single-qubit operations. With an eye on future developments, two- and three-qubit gates delivered through the global line — the remaining elements of universal global control — are the natural next milestone.

Looking toward scalability, the wiring saving must be counted at the system level. A flux-tunable transmon in a conventional layout needs one microwave line and one flux line, i.e. two control lines per qubit, plus a readout feedline shared by several qubits. With $N$ qubits per global line the count becomes $1 + 1/N$ lines per qubit: 1.5 for the $N=2$ device reported here, approaching 1 for large $N$. A shared microwave line therefore removes at most half of the control wiring as long as each qubit keeps a flux line. The flux lines, however, are not intrinsic to global control: as discussed above, they are needed today only because fabrication does not yet target the qubit frequencies precisely enough. Frequency targeting within 2\% is a necessary step for scaling superconducting processors in any case, and once it is reached the per-qubit flux lines can be dropped completely. Pulse-optimization techniques can then handle the residual 2\% inhomogeneity in both the qubit frequencies and the drive-line couplings~\cite{Aiudi2026}, and the count falls to $1/N$ control lines per qubit. Operation without flux lines is not demonstrated in this work. The relevant question that remains is what sets the practical ceiling on $N$, the number of qubits served by one line. Within the regime probed here, we identify three limiting factors: field-amplitude uniformity along increasingly branched feed networks, the precision with which coupling capacitances can be matched across qubits, and the homogeneity of qubit transition frequencies — currently restored by per-qubit flux biasing but ultimately bounded by fabrication tolerances. None of these is fundamental, and each is being addressed independently in the literature on superconducting hardware. Demonstrating that a global on-chip line can deliver local-line gate fidelity removes one uncertainty about global architectures; whether the remaining ones can be removed at scale is a question this work poses more precisely than it answers.

%\break

\textit{Acknowledgements}
We acknowledge the Israeli Quantum Computing Center (IQCC) for hosting our devices. We thank Rossella Balice, Aldo Tarascio and Giuseppe Colletta for stimulating and fruitful discussions.

\textit{Conflict of Interest}
This research was entirely and exclusively funded by Planckian srl. All authors were employees of Planckian srl at the time this research was conceived and conducted. Additionally, M.R., G.M. and F.C. are shareholders of Planckian srl.

\bibliographystyle{IEEEtran}
\bibliography{references_v4}

@article{Abrams2019,
  author = {Abrams, Deanna M. and Didier, Nicolas and Caldwell, Shane A. and Johnson, Blake R. and Ryan, Colm A.},
  title = {Methods for Measuring Magnetic Flux Crosstalk between Tunable Transmons},
  journal = {Physical Review Applied},
  volume = {12},
  number = {6},
  pages = {064022},
  numpages = {11},
  year = {2019},
  month = dec,
  doi = {10.1103/PhysRevApplied.12.064022},
}

@article{AbuGhanem2025,
  author  = {AbuGhanem, M.},
  title   = {Superconducting quantum computers: who is leading the future?},
  journal = {EPJ Quantum Technology},
  volume  = {12},
  pages   = {102},
  year    = {2025},
  month   = dec,
  doi     = {10.1140/epjqt/s40507-025-00405-7}
}

@misc{Aggarwal2026,
	title = {Suppressing microwave crosstalk in superconducting quantum processors by designing parasitic drive capacitances},
	url = {http://arxiv.org/abs/2610.36365},
	doi = {10.48550/arXiv.2610.36365},
	urldate = {2026-11-05},
	publisher = {arXiv},
	author = {Aggarwal, Anuj and Fernández-Pendás, Jorge and Fors, Simon Pettersson and Mohamed, Zakaria and Jakobsson, Halldór and Osman, Amr and Biznárová, Janka and Nylander, Andreas and Roudsari, Anita Fadavi and Rommel, Marcus and Kockum, Anton Frisk and Tancredi, Giovanna},
	month = nov,
	year = {2026},
}

@article{Aiudi2026,
  author  = {Aiudi, R. and others},
  title   = {Overcoming disorder in superconducting globally driven quantum computing},
  journal = {Physical Review A},
  volume  = {113},
  number  = {1},
  pages   = {012616},
  year    = {2026},
  month   = jan,
  doi     = {10.1103/zzzc-nqxd}
}

@article{Asaad2016,
  author  = {Asaad, S. and Dickel, C. and Langford, N. K. and Poletto, S. and Bruno, A. and Rol, M. A. and Deurloo, D. and DiCarlo, L.},
  title   = {Independent, extensible control of same-frequency superconducting qubits by selective broadcasting},
  journal = {npj Quantum Information},
  volume  = {2},
  pages   = {16029},
  year    = {2016},
  month   = aug,
  doi     = {10.1038/npjqi.2016.29}
}

@article{Bardin2020,
  author  = {Bardin, J. C. and Sank, D. and Naaman, O. and Jeffrey, E.},
  title   = {Quantum Computing: An Introduction for Microwave Engineers},
  journal = {IEEE Microwave Magazine},
  volume  = {21},
  number  = {8},
  pages   = {24--44},
  year    = {2020},
  month   = aug,
  doi     = {10.1109/MMM.2020.2993475}
}

@article{Barends2013,
  author  = {Barends, R. and others},
  title   = {Coherent {J}osephson Qubit Suitable for Scalable Quantum Integrated Circuits},
  journal = {Physical Review Letters},
  volume  = {111},
  number  = {8},
  pages   = {080502},
  year    = {2013},
  month   = aug,
  doi     = {10.1103/PhysRevLett.111.080502}
}

@article{Blais2021,
  author  = {Blais, A. and Grimsmo, A. L. and Girvin, S. M. and Wallraff, A.},
  title   = {Circuit quantum electrodynamics},
  journal = {Reviews of Modern Physics},
  volume  = {93},
  number  = {2},
  pages   = {025005},
  year    = {2021},
  month   = may,
  doi     = {10.1103/RevModPhys.93.025005}
}

@article{Bravyi2022,
  author  = {Bravyi, S. and Dial, O. and Gambetta, J. M. and Gil, D. and Nazario, Z.},
  title   = {The future of quantum computing with superconducting qubits},
  journal = {Journal of Applied Physics},
  volume  = {132},
  number  = {16},
  pages   = {160902},
  year    = {2022},
  month   = oct,
  doi     = {10.1063/5.0082975}
}

@article{Chen2012,
  author  = {Chen, Y. and others},
  title   = {Multiplexed dispersive readout of superconducting phase qubits},
  journal = {Applied Physics Letters},
  volume  = {101},
  number  = {18},
  pages   = {182601},
  year    = {2012},
  month   = oct,
  doi     = {10.1063/1.4764940}
}

@article{Chow2009,
  author  = {Chow, J. M. and others},
  title   = {Randomized Benchmarking and Process Tomography for Gate Errors in a Solid-State Qubit},
  journal = {Physical Review Letters},
  volume  = {102},
  number  = {9},
  pages   = {090502},
  year    = {2009},
  month   = mar,
  doi     = {10.1103/PhysRevLett.102.090502}
}

@article{Cioni2026,
  author  = {Cioni, F. and Menta, R. and Aiudi, R. and Polini, M. and Giovannetti, V.},
  title   = {Conveyor-belt superconducting quantum computer},
  journal = {Physical Review A},
  volume  = {113},
  pages   = {012439},
  year    = {2026},
  month   = jan,
  doi     = {10.1103/6zzp-ctyx}
}

@article{Corcoles2021,
  author  = {C{\'o}rcoles, A. D. and others},
  title   = {Exploiting Dynamic Quantum Circuits in a Quantum Algorithm with Superconducting Qubits},
  journal = {Physical Review Letters},
  volume  = {127},
  number  = {10},
  pages   = {100501},
  year    = {2021},
  month   = aug,
  doi     = {10.1103/PhysRevLett.127.100501}
}

@misc{Croot2025,
  author       = {Croot, X. and others},
  title        = {Enabling Technologies for Scalable Superconducting Quantum Computing},
  year         = {2025},
  month        = dec,
  eprint       = {2512.15001},
  url          = {https://arxiv.org/abs/2512.15001},
  archivePrefix= {arXiv},
  doi          = {10.48550/arXiv.2512.15001}
}

@article{DiCarlo2010,
  author  = {DiCarlo, L. and others},
  title   = {Demonstration of two-qubit algorithms with a superconducting quantum processor},
  journal = {Nature},
  volume  = {460},
  number  = {7252},
  pages   = {240--244},
  year    = {2009},
  month   = jul,
  doi     = {10.1038/nature08121}
}

@article{Didier2018,
  title = {Analytical modeling of parametrically modulated transmon qubits},
  author = {Didier, Nicolas and Sete, Eyob A. and da Silva, Marcus P. and Rigetti, Chad},
  journal = {Phys. Rev. A},
  volume = {97},
  issue = {2},
  pages = {022330},
  numpages = {13},
  year = {2018},
  month = {Feb},
  publisher = {American Physical Society},
  doi = {10.1103/PhysRevA.97.022330},
}

@misc{Eisert2025,
  author       = {Eisert, J. and Preskill, J.},
  title        = {Mind the gaps: The fraught road to quantum advantage},
  year         = {2025},
  month        = oct,
  eprint       = {2510.19928},
  url          = {https://arxiv.org/abs/2510.19928},
  archivePrefix= {arXiv},
  doi          = {10.48550/arXiv.2510.19928}
}

@article{Fowler2012,
  author  = {Fowler, A. G. and Mariantoni, M. and Martinis, J. M. and Cleland, A. N.},
  title   = {Surface codes: Towards practical large-scale quantum computation},
  journal = {Physical Review A},
  volume  = {86},
  number  = {3},
  pages   = {032324},
  year    = {2012},
  month   = sep,
  doi     = {10.1103/PhysRevA.86.032324}
}

@article{Gao2021,
  author  = {Gao, Y. Y. and Rol, M. A. and Touzard, S. and Wang, C.},
  title   = {Practical Guide for Building Superconducting Quantum Devices},
  journal = {PRX Quantum},
  volume  = {2},
  number  = {4},
  pages   = {040202},
  year    = {2021},
  month   = nov,
  doi     = {10.1103/PRXQuantum.2.040202}
}

@article{Gely2020,
	title = {{QuCAT}: quantum circuit analyzer tool in {Python}},
	volume = {22},
	issn = {1367-2630},
	shorttitle = {{QuCAT}},
	url = {https://iopscience.iop.org/article/10.1088/1367-2630/ab60f6},
	doi = {10.1088/1367-2630/ab60f6},
	language = {en},
	number = {1},
	urldate = {2024-03-06},
	journal = {New Journal of Physics},
	author = {Gely, Mario F and Steele, Gary A},
	month = jan,
	year = {2020},
	pages = {013025},
}

@article{Goppl2008,
  author  = {G{\"o}ppl, M. and others},
  title   = {Coplanar waveguide resonators for circuit quantum electrodynamics},
  journal = {Journal of Applied Physics},
  volume  = {104},
  number  = {11},
  pages   = {113904},
  year    = {2008},
  month   = dec,
  doi     = {10.1063/1.3010859}
}

@article{Hashim2025,
	title = {Practical {Introduction} to {Benchmarking} and {Characterization} of {Quantum} {Computers}},
	volume = {6},
	issn = {2691-3399},
	url = {https://link.aps.org/doi/10.1103/PRXQuantum.6.030202},
	doi = {10.1103/PRXQuantum.6.030202},
	language = {en},
	number = {3},
	urldate = {2026-11-12},
	journal = {PRX Quantum},
	author = {Hashim, Akel and Nguyen, Long B. and Goss, Noah and Marinelli, Brian and Naik, Ravi K. and Chistolini, Trevor and Hines, Jordan and Marceaux, J.P. and Kim, Yosep and Gokhale, Pranav and Tomesh, Teague and Chen, Senrui and Jiang, Liang and Ferracin, Samuele and Rudinger, Kenneth and Proctor, Timothy and Young, Kevin C. and Siddiqi, Irfan and Blume-Kohout, Robin},
	month = aug,
	year = {2025},
	pages = {030202},
}

@article{Hertzberg2021,
	title = {Laser-annealing {Josephson} junctions for yielding scaled-up superconducting quantum processors},
	volume = {7},
	issn = {2056-6387},
	url = {https://www.nature.com/articles/s41534-021-00464-5},
	doi = {10.1038/s41534-021-00464-5},
	language = {en},
	number = {1},
	urldate = {2024-09-30},
	journal = {npj Quantum Information},
	author = {Hertzberg, Jared B. and Zhang, Eric J. and Rosenblatt, Sami and Magesan, Easwar and Smolin, John A. and Yau, Jeng-Bang and Adiga, Vivekananda P. and Sandberg, Martin and Brink, Markus and Chow, Jerry M. and Orcutt, Jason S.},
	month = aug,
	year = {2021},
	pages = {129},
}

@misc{Huang2025,
  author       = {Huang, H.-Y. and Choi, S. and McClean, J. R. and Preskill, J.},
  title        = {The vast world of quantum advantage},
  year         = {2025},
  month        = aug,
  eprint       = {2508.05720},
  url          = {https://arxiv.org/abs/2508.05720},
  archivePrefix= {arXiv},
  doi          = {10.48550/arXiv.2508.05720}
}

@article{Hutchings2017,
  author  = {Hutchings, M. D. and others},
  title   = {Tunable Superconducting Qubits with Flux-Independent Coherence},
  journal = {Physical Review Applied},
  volume  = {8},
  number  = {4},
  pages   = {044003},
  year    = {2017},
  month   = oct,
  doi     = {10.1103/PhysRevApplied.8.044003}
}

@article{Jerger2011,
  author  = {Jerger, M. and others},
  title   = {Readout of a qubit array via a single transmission line},
  journal = {EPL (Europhysics Letters)},
  volume  = {96},
  number  = {4},
  pages   = {40012},
  year    = {2011},
  month   = nov,
  doi     = {10.1209/0295-5075/96/40012}
}

@article{Knill2008,
  author  = {Knill, E. and others},
  title   = {Randomized benchmarking of quantum gates},
  journal = {Physical Review A},
  volume  = {77},
  number  = {1},
  pages   = {012307},
  year    = {2008},
  month   = jan,
  doi     = {10.1103/PhysRevA.77.012307}
}

@article{Koch2007,
  author  = {Koch, J. and others},
  title   = {Charge-insensitive qubit design derived from the {C}ooper pair box},
  journal = {Physical Review A},
  volume  = {76},
  number  = {4},
  pages   = {042319},
  year    = {2007},
  month   = oct,
  doi     = {10.1103/PhysRevA.76.042319}
}

@article{Krantz2019,
  author  = {Krantz, P. and Kjaergaard, M. and Yan, F. and Orlando, T. P. and Gustavsson, S. and Oliver, W. D.},
  title   = {A quantum engineer's guide to superconducting qubits},
  journal = {Applied Physics Reviews},
  volume  = {6},
  number  = {2},
  pages   = {021318},
  year    = {2019},
  month   = jun,
  doi     = {10.1063/1.5089550}
}

@article{Krizan2026,
	title = {Electrical post-fabrication tuning of aluminum {Josephson} junctions at room temperature},
	volume = {6},
	issn = {2633-4356},
	url = {https://iopscience.iop.org/article/10.1088/2633-4356/ae7fe1},
	doi = {10.1088/2633-4356/ae7fe1},
	language = {en},
	number = {3},
	urldate = {2026-07-27},
	journal = {Materials for Quantum Technology},
	author = {Križan, Christian and Toselli, Maurizio and Ahmad, Irshad and Khaksaran, Hadi and Rommel, Marcus and Trnjanin, Nermin and Biznárová, Janka and Dahiya, Mamta and Hogedal, Emil and Jakobsson, Halldór and Nylander, Andreas and Bylander, Jonas and Delsing, Per and Tancredi, Giovanna},
	month = sep,
	year = {2026},
	pages = {036001},
}

@article{Li2021,
  author  = {Li, D.-Y. and others},
  title   = {Universal quantum control based on parametric modulation in superconducting circuits},
  journal = {Chinese Physics B},
  volume  = {30},
  number  = {7},
  pages   = {070308},
  year    = {2021},
  month   = jul,
  doi     = {10.1088/1674-1056/ac01c3}
}

@article{Magesan2012,
	title = {Efficient {Measurement} of {Quantum} {Gate} {Error} by {Interleaved} {Randomized} {Benchmarking}},
	volume = {109},
	copyright = {http://link.aps.org/licenses/aps-default-license},
	issn = {0031-9007, 1079-7114},
	url = {https://link.aps.org/doi/10.1103/PhysRevLett.109.080505},
	doi = {10.1103/PhysRevLett.109.080505},
	language = {en},
	number = {8},
	urldate = {2026-11-25},
	journal = {Physical Review Letters},
	author = {Magesan, Easwar and Gambetta, Jay M. and Johnson, B. R. and Ryan, Colm A. and Chow, Jerry M. and Merkel, Seth T. and Da Silva, Marcus P. and Keefe, George A. and Rothwell, Mary B. and Ohki, Thomas A. and Ketchen, Mark B. and Steffen, M.},
	month = aug,
	year = {2012},
	pages = {080505},
}

@misc{Marki2010,
  author       = {Marki, F. and Marki, C.},
  title        = {Mixer Basics Primer: A Tutorial for {RF} \& Microwave Mixers},
  howpublished = {Marki Microwave},
  year         = {2010},
  url          = {https://markimicrowave.com/technical-resources/white-papers/mixer-basics-primer/}
}

@article{Matsuda2026,
  author  = {Matsuda, R. and others},
  title   = {Selective Excitation of Superconducting Qubits with a Shared Control Line through Pulse Shaping},
  journal = {Physical Review Research},
  volume  = {8},
  number  = {1},
  pages   = {L012003},
  year    = {2026},
  doi     = {10.1103/xw1s-dt16}
}

@misc{Mayer2025,
  author       = {Mayer, T. and others},
  title        = {{CMOS}-Compatible, Wafer-Scale Processed Superconducting Qubits Exceeding Energy Relaxation Times of 200~$\mu$s},
  year         = {2025},
  month        = may,
  eprint       = {2505.08424},
  url          = {https://arxiv.org/abs/2505.08424},
  archivePrefix= {arXiv},
  doi          = {10.48550/arXiv.2505.08424}
}

@article{Menta2025,
  author  = {Menta, R. and Cioni, F. and Aiudi, R. and Polini, M. and Giovannetti, V.},
  title   = {Globally driven superconducting quantum computing architecture},
  journal = {Physical Review Research},
  volume  = {7},
  pages   = {L012065},
  year    = {2025},
  doi     = {10.1103/PhysRevResearch.7.L012065}
}

@misc{Menta2026,
  author       = {Menta, R. and others},
  title        = {Quantum error correction with global control},
  year         = {2026},
  month        = aug,
  url       = {https://arxiv.org/abs/2608.05821},
  archivePrefix= {arXiv},
  doi          = {10.48550/arXiv.2608.05821}
}

@misc{Mohseni2024,
  author       = {Mohseni, M. and others},
  title        = {How to Build a Quantum Supercomputer: Scaling from Hundreds to Millions of Qubits},
  year         = {2024},
  month        = nov,
  eprint       = {2411.10406},
  archivePrefix= {arXiv},
  url          = {http://arxiv.org/abs/2411.10406}
}

@article{Motzoi2009,
  author  = {Motzoi, F. and Gambetta, J. M. and Rebentrost, P. and Wilhelm, F. K.},
  title   = {Simple Pulses for Elimination of Leakage in Weakly Nonlinear Qubits},
  journal = {Physical Review Letters},
  volume  = {103},
  number  = {11},
  pages   = {110501},
  year    = {2009},
  month   = sep,
  doi     = {10.1103/PhysRevLett.103.110501}
}

@article{Mundada2019,
  author  = {Mundada, P. and Zhang, G. and Hazard, T. and Houck, A.},
  title   = {Suppression of Qubit Crosstalk in a Tunable Coupling Superconducting Circuit},
  journal = {Physical Review Applied},
  volume  = {12},
  number  = {5},
  pages   = {054023},
  year    = {2019},
  month   = nov,
  doi     = {10.1103/PhysRevApplied.12.054023}
}

@article{Niskanen2007,
  author  = {Niskanen, A. O. and Harrabi, K. and Yoshihara, F. and Nakamura, Y. and Lloyd, S. and Tsai, J. S.},
  title   = {Quantum Coherent Tunable Coupling of Superconducting Qubits},
  journal = {Science},
  volume  = {316},
  number  = {5825},
  pages   = {723--726},
  year    = {2007},
  month   = may,
  doi     = {10.1126/science.1141324}
}

@article{Pappas2024,
	title = {Alternating-bias assisted annealing of amorphous oxide tunnel junctions},
	volume = {5},
	issn = {2662-4443},
	url = {https://www.nature.com/articles/s43246-024-00596-z},
	doi = {10.1038/s43246-024-00596-z},
	language = {en},
	urldate = {2024-09-16},
	journal = {Communications Materials},
	author = {Pappas, David P. and Field, Mark and Kopas, Cameron J. and Howard, Joel A. and Wang, Xiqiao and Lachman, Ella and Oh, Jinsu and Zhou, Lin and Gold, Alysson and Stiehl, Gregory M. and Yadavalli, Kameshwar and Sete, Eyob A. and Bestwick, Andrew and Kramer, Matthew J. and Mutus, Josh Y.},
	month = aug,
	year = {2024},
	pages = {150},
}

@article{Paghi2025,
	title = {Supercurrent {Time} {Division} {Multiplexing} with {Solid}-{State} {Integrated} {Hybrid} {Superconducting} {Electronics}},
	volume = {16},
	url = {https://www.nature.com/articles/s41467-025-62931-3},
	doi = {10.1038/s41467-025-62931-3},
	urldate = {2026-07-28},
	journal = {Nature Communications},
	author = {Paghi, Alessandro and Borgongino, Laura and Tortorella, Simone and Simoni, Giorgio De and Strambini, Elia and Sorba, Lucia and Giazotto, Francesco},
	month = sep,
	year = {2025},
	pages = {8442},
}

@book{Pozar2012,
  author    = {Pozar, D. M.},
  title     = {Microwave Engineering},
  edition   = {4th},
  publisher = {John Wiley \& Sons Inc.},
  year      = {2012},
  url       = {https://www.wiley.com/en-us/Microwave+Engineering\%2C+4th+Edition-p-9781118213636}
}

@article{Probst2015,
	title = {Efficient and robust analysis of complex scattering data under noise in microwave resonators},
    author = {Probst, S. and Song, F. B. and Bushev, P. A. and Ustinov, A. V. and Weides, M.},
	journal = {Review of Scientific Instruments},
    volume = {86},
    number  = {2},
    pages = {024706},
	year = {2015},
	month = feb,
	doi = {10.1063/1.4907935},
}

@article{Reed2012,
  author  = {Reed, M. D. and others},
  title   = {Realization of three-qubit quantum error correction with superconducting circuits},
  journal = {Nature},
  volume  = {482},
  pages   = {382--385},
  year    = {2012},
  month   = feb,
  doi     = {10.1038/nature10786}
}

@misc{Riccardi2026,
  author       = {Riccardi, M. and others},
  title        = {Experimental observation of dynamical blockade between transmon qubits via {ZZ} interaction engineering},
  year         = {2026},
  month        = jan,
  url       = {https://arxiv.org/abs/2601.11714},
  archivePrefix= {arXiv},
  doi          = {10.48550/arXiv.2601.11714}
}

@article{Rosenberg2017,
  author  = {Rosenberg, D. and others},
  title   = {{3D} integrated superconducting qubits},
  journal = {npj Quantum Information},
  volume  = {3},
  pages   = {42},
  year    = {2017},
  month   = oct,
  doi     = {10.1038/s41534-017-0044-0}
}

@misc{Shi2023,
  author       = {Shi, P. and Yuan, J. and Yan, F. and Yu, H.},
  title        = {Multiplexed control scheme for scalable quantum information processing with superconducting qubits},
  year         = {2023},
  month        = dec,
  eprint       = {2312.06911},
  url          = {https://arxiv.org/abs/2312.06911},
  archivePrefix= {arXiv},
  doi          = {10.48550/arXiv.2312.06911}
}

@misc{Song2026,
	title = {Microwave {Crosstalk} in {Planar} {Superconducting} {Quantum} {Devices}},
	url = {http://arxiv.org/abs/2606.02440},
	doi = {10.48550/arXiv.2606.02440},
	urldate = {2026-06-03},
	publisher = {arXiv},
	author = {Song, Yongxin and Hagmann, Dominic and Dalton, Kieran and Henrich, Felix and Wagner, Felix and Panah, Mohsen Bahrami and Pechal, Marek and Wallraff, Andreas},
	month = jun,
	year = {2026},
	note = {arXiv:2606.02440 [quant-ph]},
}

@article{Takeuchi2024,
  author  = {Takeuchi, N. and Yamae, T. and Yamashita, T. and Yamamoto, T. and Yoshikawa, N.},
  title   = {Microwave-multiplexed qubit controller using adiabatic superconductor logic},
  journal = {npj Quantum Information},
  volume  = {10},
  pages   = {53},
  year    = {2024},
  month   = jun,
  doi     = {10.1038/s41534-024-00849-2}
}

@article{VanDamme2024,
  author  = {Van Damme, J. and others},
  title   = {Advanced {CMOS} manufacturing of superconducting qubits on 300 mm wafers},
  journal = {Nature},
  volume  = {634},
  pages   = {74--79},
  year    = {2024},
  month   = oct,
  doi     = {10.1038/s41586-024-07941-9}
}

@article{Yan2018,
  title = {Tunable Coupling Scheme for Implementing High-Fidelity Two-Qubit Gates},
  author = {Yan, Fei and Krantz, Philip and Sung, Youngkyu and Kjaergaard, Morten and Campbell, Daniel L. and Orlando, Terry P. and Gustavsson, Simon and Oliver, William D.},
  journal = {Phys. Rev. Appl.},
  volume = {10},
  issue = {5},
  pages = {054062},
  numpages = {9},
  year = {2018},
  month = {Nov},
  publisher = {American Physical Society},
  doi = {10.1103/PhysRevApplied.10.054062},
}

@article{Zhao2022,
  author  = {Zhao, Y. and others},
  title   = {Realization of an Error-Correcting Surface Code with Superconducting Qubits},
  journal = {Physical Review Letters},
  volume  = {129},
  number  = {3},
  pages   = {030501},
  year    = {2022},
  month   = jul,
  doi     = {10.1103/PhysRevLett.129.030501}
}

@article{Zhao2023,
  author  = {Zhao, P. and others},
  title   = {Baseband control of superconducting qubits with shared microwave drives},
  journal = {Physical Review Applied},
  volume  = {19},
  number  = {5},
  pages   = {054050},
  year    = {2023},
  month   = may,
  doi     = {10.1103/PhysRevApplied.19.054050}
}

@misc{Zhao2024,
  author       = {Zhao, P.},
  title        = {A multiplexed control architecture for superconducting qubits with row-column addressing},
  year         = {2024},
  month        = mar,
  url       = {https://arxiv.org/abs/2403.03717},
  archivePrefix= {arXiv},
  doi          = {10.48550/arXiv.2403.03717}
}

\EOD

\end{document}

%\history{Date of publication xxxx 00, 0000, date of current version xxxx 00, 0000.}
%\doi{10.1109/TQE.2020.DOI}

\title{Global driving of superconducting qubits through a shared control line}

\author{\uppercase{Marco Riccardi\authorrefmark{1,*},
Mosè Guerini\authorrefmark{1,*},
Aviv Glezer Moshe\authorrefmark{1,*},
Guido Menichetti\authorrefmark{1},
Trinidad B. Lanta\~no\authorrefmark{1},
Francesco Zanasi\authorrefmark{1},
Francesco Caravelli\authorrefmark{1},
and Daniel Szombati}\authorrefmark{1}}
\address[1]{Planckian srl, I-56127 Pisa, Italy.}
\tfootnote{This research was privately funded by Planckian srl, which develops quantum computing hardware and globally controlled superconducting architectures. All authors were employees of Planckian at the time this research was conducted. M.R.,  G.M. and F.C. are shareholders of Planckian srl.}
\address[*]{These authors contributed equally to this work.}

\markboth
{Author \headeretal: Preparation of Papers for IEEE Transactions on Quantum Engineering}
{Author \headeretal: Preparation of Papers for IEEE Transactions on Quantum Engineering}

\corresp{Corresponding authors: Marco Riccardi (email: mriccardi@planckian.co), Daniel Szombati (email: dszombati@planckian.co).}
% --- revision: label this file as the Supplementary Material and replace the template running head ---
\title{Supplementary Material: Global driving of superconducting qubits through a shared control line}
\markboth
{Riccardi \headeretal: Supplementary Material: Global driving of superconducting qubits through a shared control line}
{Riccardi \headeretal: Supplementary Material: Global driving of superconducting qubits through a shared control line}
\titlepgskip=-15pt

\maketitle

\section{Setup description}
\begin{figure*}[h]
\centering
\includegraphics[width=0.8\textwidth]{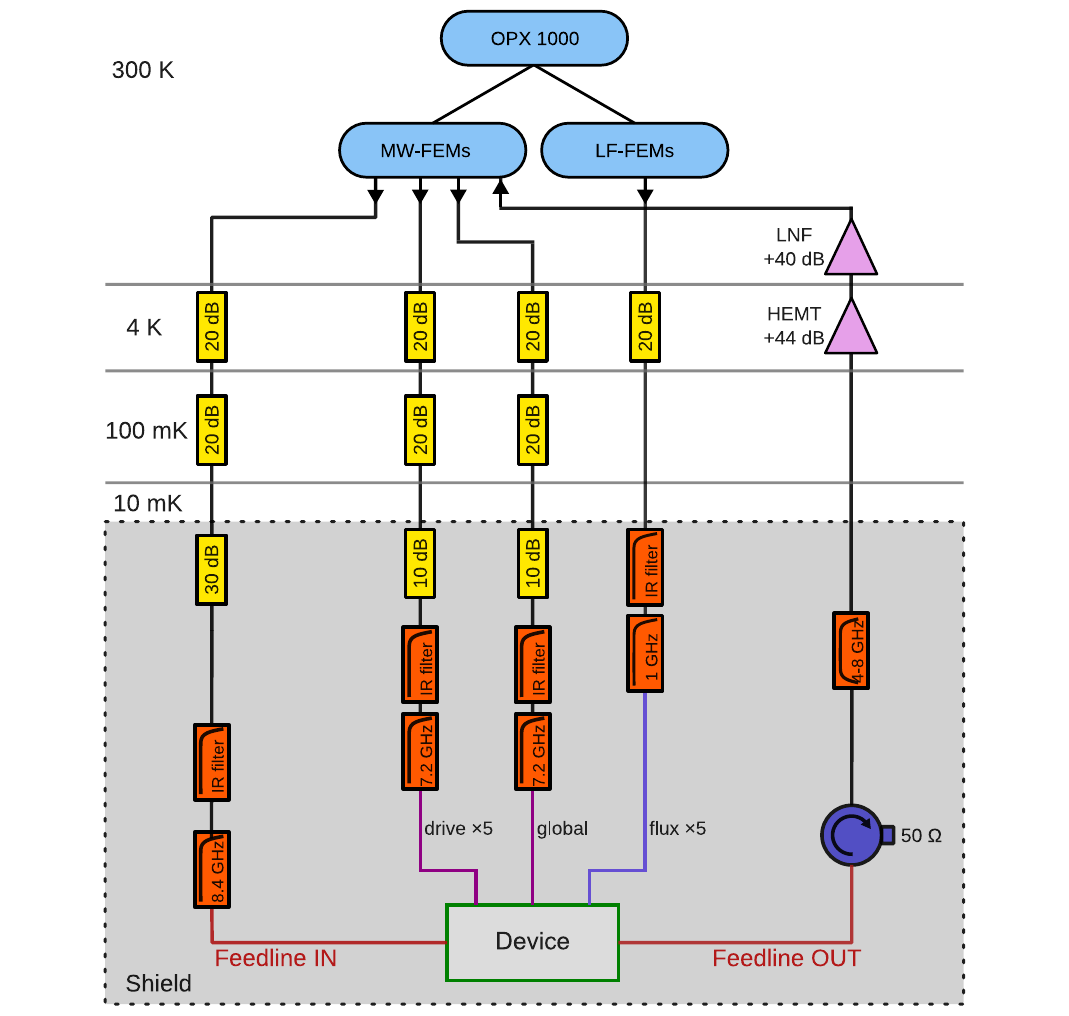}
\caption{The measurement setup. The sample is marked with green for clarity. The arrows near each FEM mark the direction of the signal flow.}
\label{S1_3Q1}
\end{figure*}

The diagram of the setup used for the measurements is shown in Fig.~\ref{S1_3Q1}.
The sample was mounted on a commercial Quantum Machines QCage.64 holder and enclosed in a shield consisting of an outer $\mu$-metal layer and an inner aluminum surface. Attenuators at several temperature stages provide a total attenuation of 70\,dB on readout lines, 50\,dB on the drive lines and 20\,dB on the flux lines. The readout input lines include an 8.4\,GHz low-pass filter, the drive lines a 7.2\,GHz low-pass filter, and the flux lines a 1\,GHz low-pass filter; all lines also include an Eccosorb (IR) filter. The readout signal is generated using a Quantum Machines OPX1000 microwave front-end module (MW-FEM). The signal, after passing through the sample feedline, travels through one isolator, a 4–8\,GHz band-pass filter, a +44\,dB high-electron-mobility-transistor (HEMT) amplifier, and a +40\,dB room-temperature amplifier, before returning to the same MW-FEM input channel where it is digitized and demodulated internally. We use the low-frequency front end module (LF-FEM) to bias the flux lines up to 0.5\,V.

\section{Flux crosstalk calibration}

In multi-qubit devices, the flux generated by the current in one bias line can also thread the SQUID loops of other qubits and couplers. We describe this crosstalk by the effective voltage $\tilde{V}_j=V_j + \sum_{i\neq j}C_{ji}V_i$ that sets the flux on qubit $j$, where $V_j$ is the voltage applied on its own line and the crosstalk coefficient $C_{ji}$ is the fraction of the voltage on the line of qubit $i$ that acts on qubit $j$.

To characterize this crosstalk we employ the resonator method introduced by Abrams \emph{et al.}\ \cite{Abrams2019}, which relies on each readout resonator inheriting the flux periodicity of the qubit it is coupled to. The resonator frequency is thus a periodic function of the voltage on the flux line of its qubit. Flux leaking from another line does not change the shape of this curve but only shifts it. For each qubit-line pair we spectroscopically measure the resonator of qubit $j$ while sweeping the voltage on its own line over about one flux quantum $\Phi_0$, with qubit $i$ biased at $-\Phi_0\,$, 0 and $+\Phi_0\,$. These bias values are chosen such that qubit $i$ stays at the same frequency over the three measurements.

\begin{figure*}[h]
\centering
\includegraphics[width=0.9\textwidth]{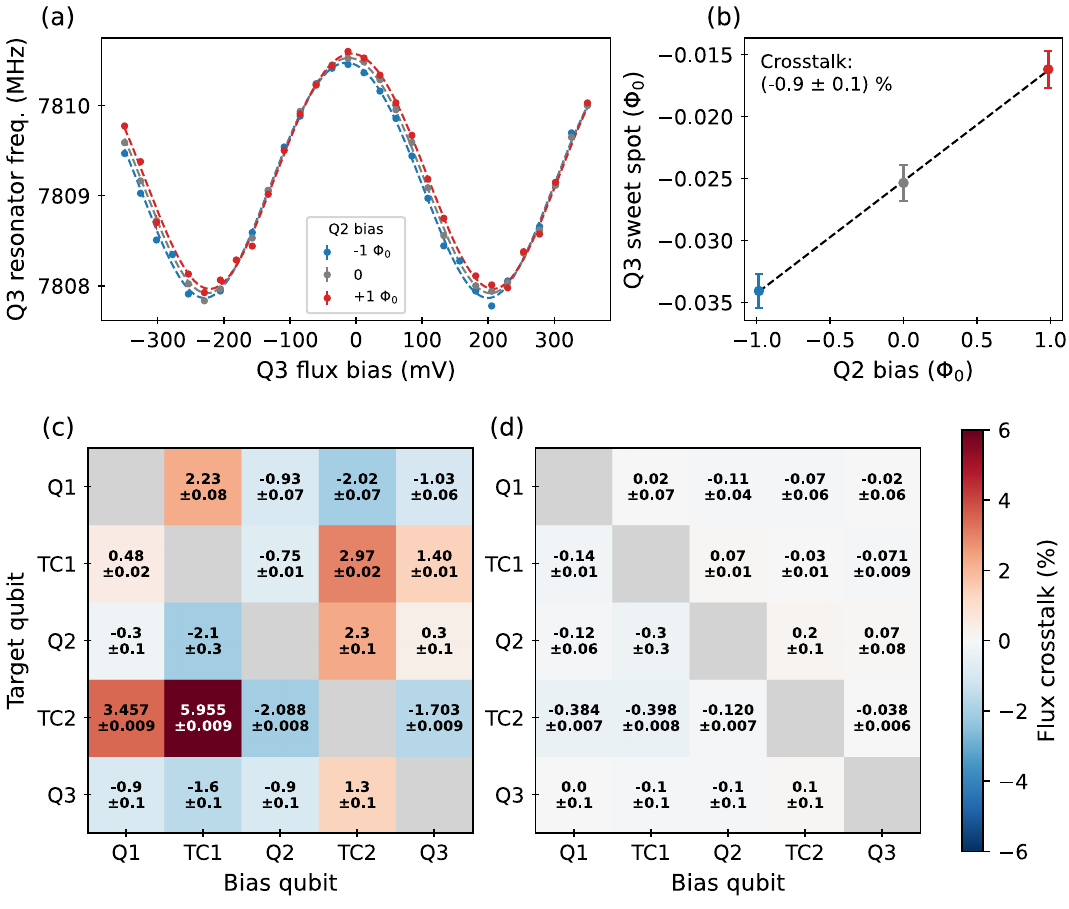}
\caption{Flux crosstalk characterization with the resonator method. \textbf{(a)}~Resonance frequency of Q3 readout resonator versus the voltage on its own flux line, with Q2 biased at $-\Phi_0$ (blue), $0$ (grey) and $+\Phi_0$ (red). Dashed lines: global fit of the three curves with Eqs.~(\ref{eq:fr})--(\ref{eq:EJ}). \textbf{(b)}~Q3 sweet spot versus Q2 bias, with a linear fit (dashed line); the slope gives $C_{32}$, from which the crosstalk $X_{32}$ follows. \textbf{(c)}~Flux-crosstalk matrix $X_{ji}$ (target $j$, bias $i$), in percent, without compensation: mean $\langle|X_{ji}|\rangle = 1.7\%$, maximum $6.0\%$. \textbf{(d)}~Same as (c), with the crosstalk compensation applied: mean $\langle|X_{ji}|\rangle = 0.12\%$, maximum $0.4\%$. All error bars and uncertainties are $1\sigma$: from the fit of the complex transmission in (a), from the global fit in (b), and from the linear fit in (c) and (d).}
\label{S2_3Q1}
\end{figure*}

At each point the resonator frequency is obtained from a fit of the complex transmission \cite{Probst2015}. The dependence of the resonance frequency $f_r$ on the voltage $V_j$ applied to the flux line of the target qubit is described by \cite{Koch2007, Blais2021},
\begin{equation}
f_r(V_j) = f_{r,0} + \frac{g^2}{f_{r,0} - f_q(V_j)},
\label{eq:fr}
\end{equation}
where $f_{r,0}$ is the bare resonator frequency and $g$ the qubit--resonator coupling.
The qubit frequency is given by the perturbative expansion of the transmon $0$--$1$ transition~\cite{Didier2018},
\begin{equation}
f_q(V_j) = \sqrt{8E_J(\varphi_j)E_C} - E_C\left(1 + \frac{\xi}{2^2} + \frac{21\,\xi^2}{2^7} + \frac{19\,\xi^3}{2^7}\right),
\label{eq:fq}
\end{equation}
with $\xi = \sqrt{2E_C/E_J}$. In the above, $E_J$ is the Josephson energy of the asymmetric SQUID, which depends on the reduced flux $\varphi_j$ as~\cite{Didier2018}
\begin{equation}
E_J(\varphi_j) =\sqrt{E_{J1}^2 + E_{J2}^2 + 2E_{J1}E_{J2}\cos(2\pi\varphi_j)},
\label{eq:EJ}
\end{equation}
where $E_{J1}$ and $E_{J2}$ are the Josephson energies of the two junctions. $E_C$ is the charging energy of the qubit. For each qubit pair, the three tuning curves are fitted together using Eqs.~(\ref{eq:fr})--(\ref{eq:EJ}) and are shown in Fig.~\ref{S2_3Q1}(a).

The coefficient $C_{ji}$ is given by the linear dependence of the sweet spot position on the bias voltage $V_j^{ss}=V_{j,0}^{ss}-C_{ji}V_i$, see Fig.~\ref{S2_3Q1}(b). Expressing each voltage in units of the flux quantum of its own line, the voltage-crosstalk becomes the flux ratio $X_{ji}=C_{ji}P_i/P_j$, where $P_i$ is the voltage corresponding to one flux quantum. The resulting flux-crosstalk matrix is shown in Fig.~\ref{S2_3Q1}(c): the mean absolute crosstalk is $1.7\%$, and the largest one $6.0\%$.

Collecting all the voltage-crosstalk coefficients into a matrix $C$, with $C_{jj}=1$, the effective voltages on all qubits read $\tilde{\mathbf{V}} = C\,\mathbf{V}$. Applying the voltages $\mathbf{V} = C^{-1}\tilde{\mathbf{V}}$ therefore sets each qubit to its intended effective voltage. We loaded $C^{-1}$ into the crosstalk-correction matrix of the OPX1000 LF-FEM, so that every flux pulse played on one line is accompanied by compensating pulses on the other lines. To verify the compensation, we repeated the full measurement with the correction applied, and plot the results in Fig.~\ref{S2_3Q1}(d). The mean absolute crosstalk decreased to $0.12\%$, confirming the effectiveness of the correction.

\section{Qubit exchange interaction}
\subsection{Q1-Q2 direct coupling}
We present here measurements of the exchange interaction $2g_{\rm iSWAP}$ between Q1 and Q2 as a function of TC1 frequency, which we used to set the couplers at their interaction-off point for the RB/IRB measurements. For this experiment, Q1 and Q3 are parked at $3.65$~GHz and TC2 at $5.16$~GHz, while Q2 is biased at $4.02$~GHz. The measurement sequence starts with a $\pi$-pulse on Q1, followed by a flux pulse that brings Q2 into resonance with Q1 at $3.65$~GHz. A flux pulse of varying length $\tau$ and amplitude is then sent on TC1, before both flux pulses are switched off and Q2 is read out (see the inset in Fig.~\ref{S5_3Q1}(a)).
Assuming that the first flux pulse brings Q1 and Q2 into resonance, the amplitude of the flux pulse on TC1 modifies the frequency of the coupler and, therefore, the magnitude of $2g_{\rm iSWAP}$ \cite{Yan2018}. For each flux amplitude, the population of Q2 oscillates as a function of $\tau$ with frequency $\sqrt{(2g_{\rm iSWAP})^2+\Delta^2}$, where $\Delta$ is a possible residual detuning between Q1 and Q2. To precisely identify when Q1 and Q2 are resonant, this measurement is repeated while sweeping the Q2 flux-pulse amplitude, obtaining a chevron pattern as in Fig.~\ref{S5_3Q1}(b). From the oscillation frequency at the chevron's center, where the oscillations are slowest and the contrast is maximum, we extract the exchange coupling when Q1 and Q2 are precisely on resonance. Repeating the chevron measurement at different TC1 frequencies allows us to extract the full dependence of $2g_{\rm iSWAP}$ on the TC1 frequency, presented in Fig.~\ref{S5_3Q1}(a), along with a numerical simulation and an analytic calculation \cite{Yan2018, Gely2020}. The interaction shows a monotonic behavior, crossing zero around 5.4 GHz and therefore setting the operating frequency for the couplers.

Both the numerical and analytical predictions are computed using the capacitance values extracted from Ansys Q3D. These simulations show a constant offset, lying $0.6$--$0.7$~MHz above the measured values. We fitted the experimental data with a circuit model where the circuit capacitances are free parameters, while the qubit frequencies and anharmonicities are fixed to their experimental values. We then used the fitted capacitances to rerun the numerical simulation, which reproduces the measured coupling almost perfectly (orange line in Fig.~\ref{S5_3Q1}(a)). Compared with the original design values, the fitted shunt capacitances differ on average by $\sim6\%$, compatible with variation of the junction capacitance during fabrication. The nearest-neighbor coupling capacitances increase by $\sim4\%$, while the largest deviation is in the direct Q1--Q2 capacitance, which is $16\%$ lower than designed and is known to strongly affect the position of the zero-coupling frequency \cite{Yan2018}. In absolute terms, this corresponds to a deviation from the design value of about 15 aF, which we attribute to packaging effects.

\subsection{Q1-Q3 residual coupling}
\begin{figure*}[h]
\centering
\includegraphics[width=1.0\textwidth]{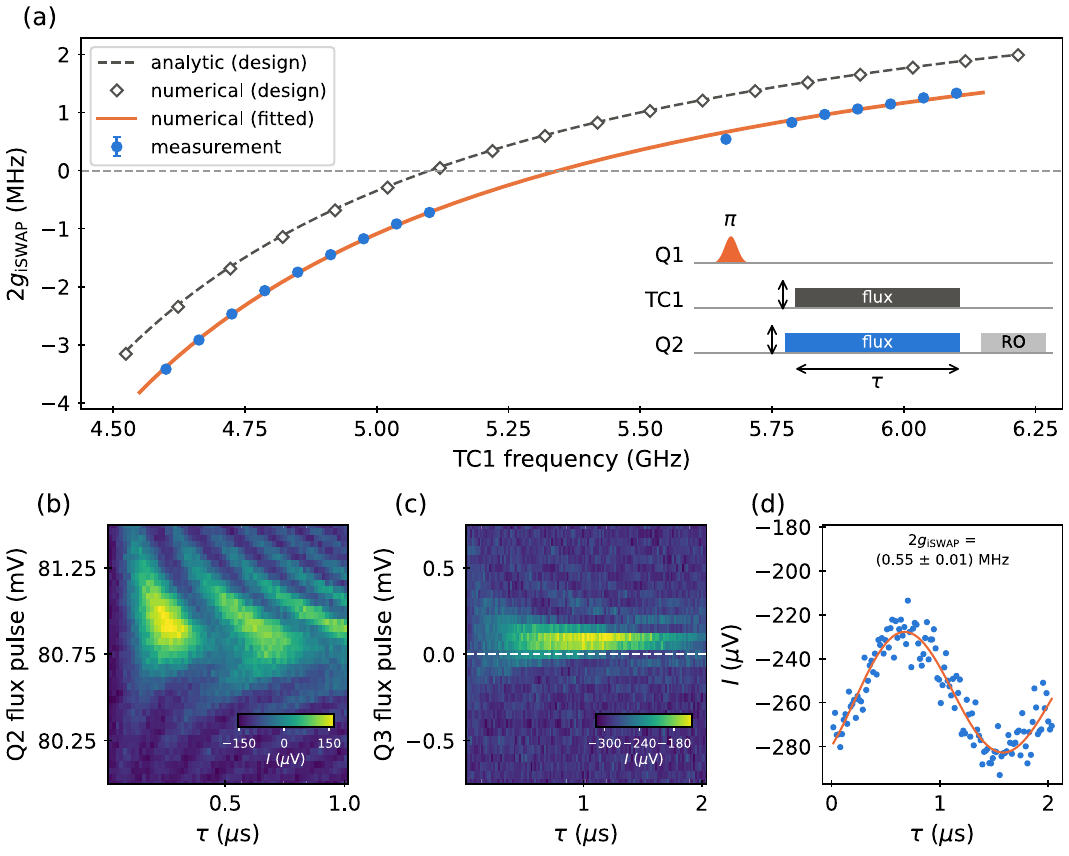}
\caption{Exchange interaction between the qubits of the chain.
\textbf{(a)}~Effective exchange coupling $2g_{\rm iSWAP}$ between Q1 and Q2 as a function of the frequency of coupler TC1, with Q1 and Q3 at $3.65$~GHz, TC2 at $5.16$~GHz, and Q2 flux-pulsed into resonance with Q1. Dashed line: analytic expression of Ref.~\cite{Yan2018}; open diamonds: numerical diagonalization of the full five-transmon circuit. Both use the capacitances simulated for the design, without any fit. Orange line: numerical diagonalization with the capacitances fitted to the measured coupling. Blue points: measurement. At each TC1 frequency, $2g_{\rm iSWAP}$ is extracted from an iSWAP chevron. Inset: pulse sequence. Due to low oscillation contrast and low coherence, it was not possible to measure interactions smaller than $\sim0.5$~MHz. \textbf{(b)}~iSWAP chevron between Q1 and Q2: Q1 is excited with a $\pi$ pulse, Q2 is flux-pulsed close to resonance with Q1 and TC1 is pulsed to the interaction point.
\textbf{(c)}~Residual-swap chevron between Q1 and Q3 at the RB/IRB working point, with TC1 and TC2 at their approximate interaction-off point. The dashed line marks the cut shown in (d), taken at 0~mV, which corresponds to the static RB/IRB configuration and is slightly detuned from the chevron center (exact Q1-Q3 resonance). \textbf{(d)}~Cut of (c) at zero flux-pulse amplitude, with a damped-cosine fit giving $2g_{\rm iSWAP} = 0.55 \pm 0.01$~MHz. The flux-pulse amplitudes in (b)-(c) are relative to the static DC flux bias of each qubit.}
\label{S5_3Q1}
\end{figure*}

At the RB/IRB working point (Q1-Q3 resonant at $3.70$~GHz, TC1-TC2 at their approximate interaction-off points $5.43$~GHz, Q2 at its LSS to further suppress interactions), the same type of experiment was repeated to evaluate a possible residual iSWAP interaction between Q1 and Q3. The corresponding chevron (obtained sweeping Q3 flux amplitude, with TC1 and TC2 fixed), is shown in Fig.~\ref{S5_3Q1}(c). The chevron is centered around 0.1 mV, where the two qubits are resonant. A linecut at 0 mV (white dashed line, Fig.~\ref{S5_3Q1}(d)) yields the residual iSWAP interaction $2g_{\rm iSWAP, Q1-Q3}=0.55\pm0.01$~MHz at the operating point. $0$~mV corresponds to the configuration used for RB/IRB in the main text, where the qubits are slightly off resonance (see Table 1 in the main text).

\section{Drive crosstalk}
Since, at the operating point, Q1 and Q3 are resonant, drive crosstalk can be particularly important in this configuration. In this section, we study how one spectator qubit is affected by a drive signal on the other target qubit.

\begin{figure*}[h]
\centering
\includegraphics[width=1\textwidth]{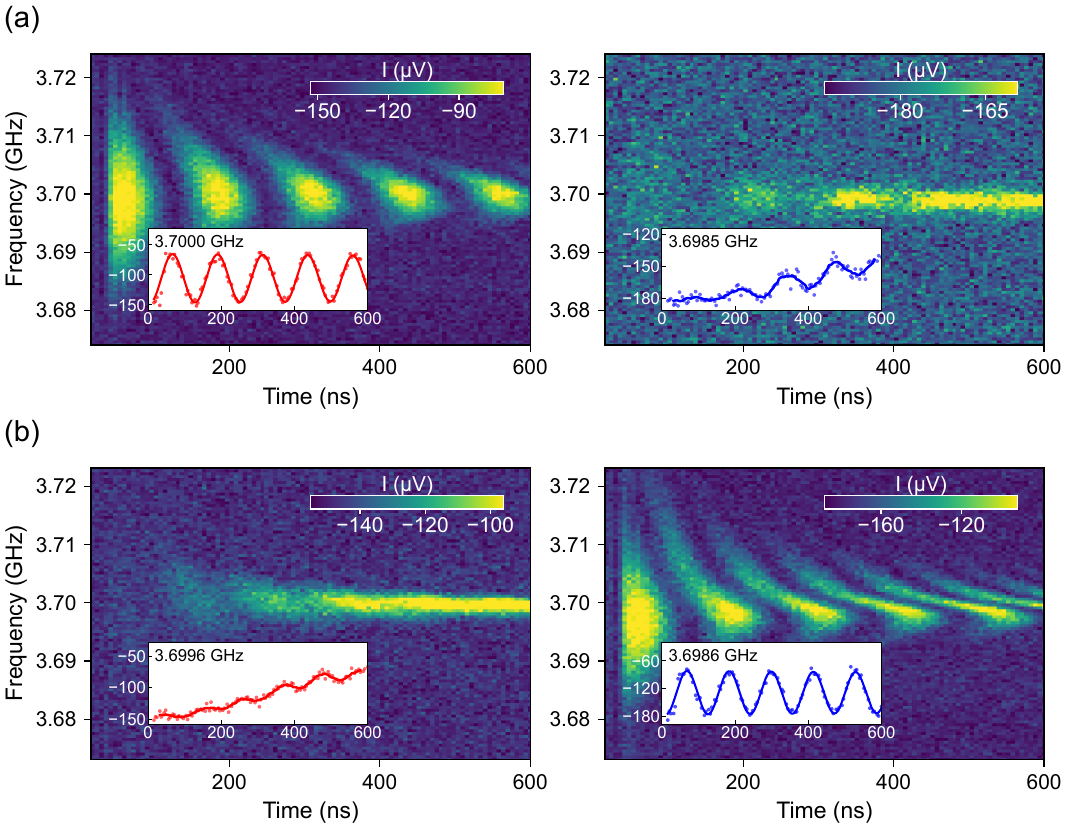}
\caption{Readout voltage acquired with multiplexed readout when driving Q1 \textbf{(a)} and Q3 \textbf{(b)} through their local line. Insets plot the voltage trace at the chevron center. The target qubit shows coherent Rabi oscillations, while the spectator is also partially excited.}
\label{SI_xtalk}
\end{figure*}

To do so, we drive either Q1 or Q3 with a tone of varying frequency and length, and then perform multiplexed readout to read the state of both qubits. Figure~\ref{SI_xtalk} shows the resulting chevron patterns, acquired when either Q1 (Fig.~\ref{SI_xtalk}(a)) or Q3 (Fig.~\ref{SI_xtalk}(b)) was driven through its local line. Both panels show a similar behaviour: the target qubit (Q1 in (a) and Q3 in (b)) is coherently driven by the signal, while some excitation also leaks to the spectator qubit.
Interestingly, the readout voltage of the spectator qubit does not oscillate but steadily rises with time. In both cases, the periodic ripples in the signal have a frequency of about 8 MHz that closely matches the Rabi frequency of the target qubit (about 8.1 MHz). This behaviour differs from that usually observed in the presence of drive crosstalk, where the signal from the target qubit's drive line directly excites the spectator and induces coherent oscillations at a smaller frequency \cite{Song2026}. We instead attribute this slow rise to energy leaking from the target to the spectator qubit through the whole device chain composed of the additional two couplers and the middle qubit \cite{Aggarwal2026}. This conclusion is supported by Ansys Q3D simulations, from which we extract a small (< 1.5 aF) capacitance between a spectator qubit and the drive line of the target, therefore leading to negligible direct coupling.

\section{Benchmarking data}
\begin{figure*}[]
\centering
\includegraphics[width=1\textwidth]{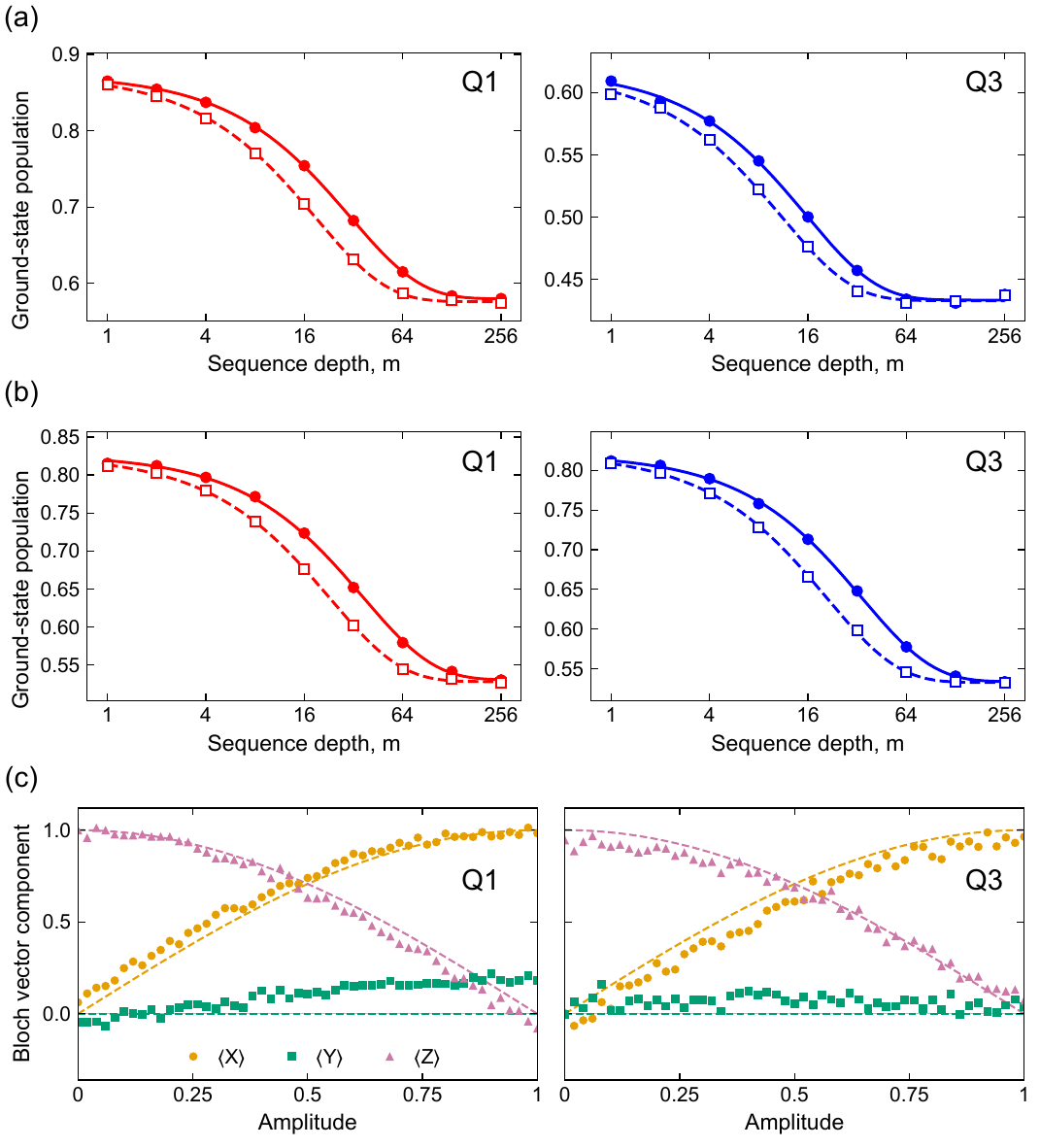}
\caption{\textbf{(a)} Representative RB (full circles) and IRB (open squares) traces acquired with the local lines. The extracted fidelities are $F_C = 99.14\%$ and $F_H = 99.00\%$ for Q1 and $F_C = 98.35\%$ and $F_H = 98.68\%$ for Q3. Each point is an average over 5000 different Clifford sequences, each repeated 25 times. Error bars are hidden by the points. \textbf{(b)} Same as in panel (a), but with the global line. The extracted fidelities are $F_C = 99.28\%$ and $F_H = 99.20\%$ for Q1 and $F_C = 99.23\%$ and $F_H = 99.08\%$ for Q3. \textbf{(c)} Bloch vector components as a function of the amplitude of an H-gate pulse applied through the shared line. The dashed lines show the ideal behaviour.}
\label{SI_bench}
\end{figure*}

We provide here some benchmarking data to support the results presented in the main text. Figs.~\ref{SI_bench}(a) and~\ref{SI_bench}(b) show representative traces of both RB and IRB performed through the local and global lines. In both cases, the ground state population decreases faster during the IRB protocol due to a longer and more complex sequence. In particular, the Hadamard gate is implemented as a virtual $\pi$ rotation around the $z$ axis followed by a $\pi/2$ rotation around the $y$ axis. The fact that the population is not bounded between 1 and 0.5 is a signature of state preparation and measurement (SPAM) errors, which do not affect the shape of the curves and therefore do not alter the measured fidelities.

Figure~\ref{SI_bench}(c) plots the Bloch vector components of the qubits as the amplitude of an H-gate pulse applied through the global line is increased. The experiment is the same as that shown in Fig.~3(b) of the main text, where the Q3 calibration was employed. Indeed, the components of Q3 follow their ideal path marked by the dashed lines, while the vector of Q1 deviates from the ideal behaviour and slightly overshoots the final state (pink data).

\subsection{Benchmarking using Q1 calibration}
\begin{figure*}[]
\centering
\includegraphics[width=1\textwidth]{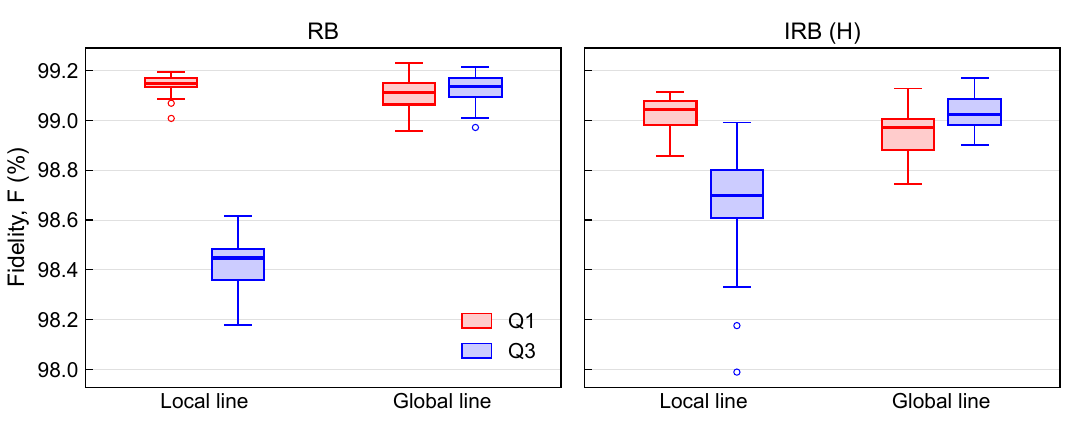}
\caption{Same as Fig.~3(a) in the main text but using the calibrated amplitude for Q1.}
\label{SI_bench_Q1}
\end{figure*}

We show in Fig.~\ref{SI_bench_Q1} RB and IRB fidelities measured with the local lines (same data as in the main text) and with the global line using the calibrated amplitude for Q1. For Q3, the global line leads to a significant improvement in the fidelities, as already discussed in the main text. However, for Q1 the fidelity slightly worsens with the global line, albeit not in a statistically-significant way.

The measured RB fidelities with the local line are $F_C$ are $(99.15 \pm 0.03)\%$ for Q1 and $(98.42 \pm 0.10)\%$ for Q3, while the average H fidelity extracted from IRB is $(99.02 \pm 0.07)\%$ for Q1 and $(98.69 \pm 0.19)\%$ for Q3. Using the global line, we measure RB fidelities of $(99.11 \pm 0.07)\%$ for Q1 and $(99.13 \pm 0.06)\%$ for Q3; while we obtain $(98.95 \pm 0.09)\%$ for Q1 and $(99.03 \pm 0.07)\%$ for Q3 in the case of IRB.

\section{Asymmetric global drive line}
\begin{figure*}[h]
\centering
\includegraphics{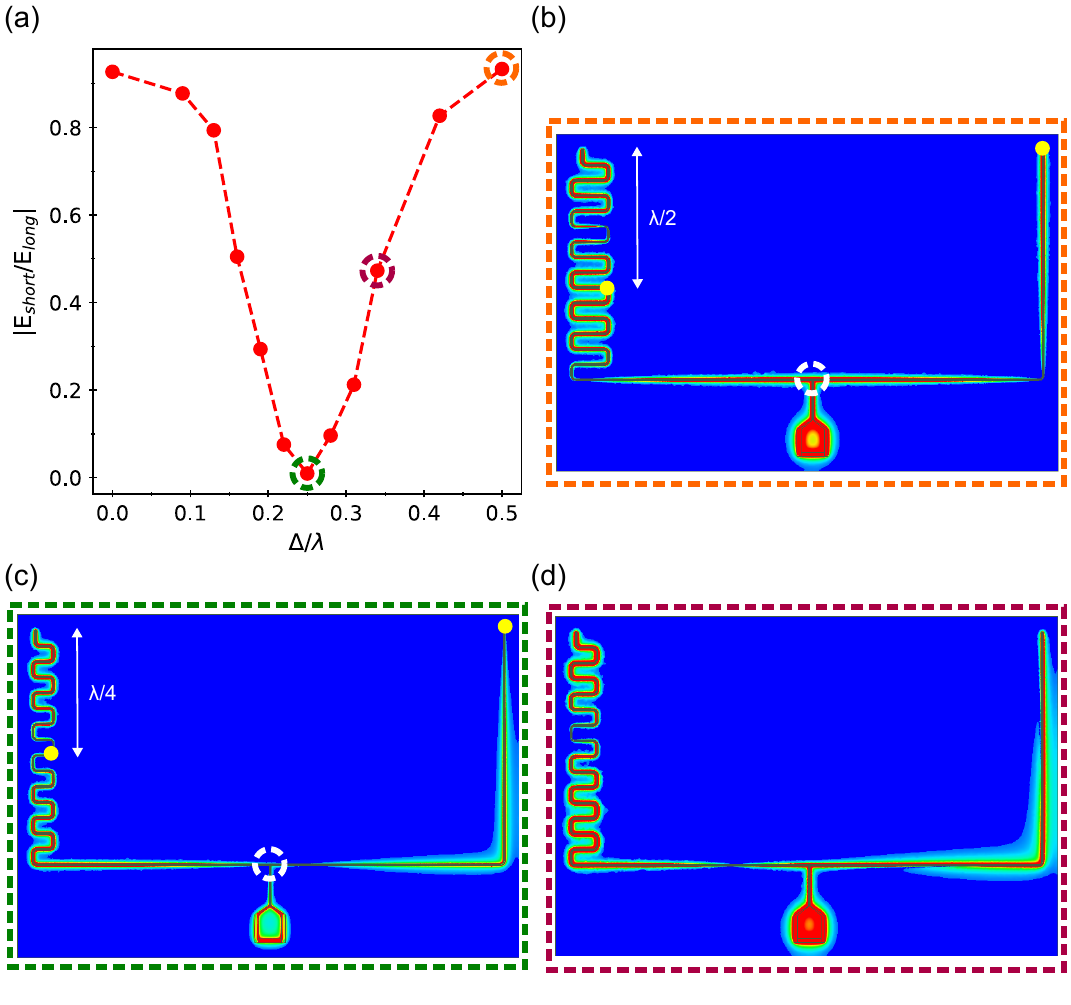}
\caption{\textbf{(a)} Ratio of the field magnitudes at the end of the short and long branch as a function of $\Delta / \lambda$. The full points are the simulation data, while the dotted line is a guide for the eye. The dotted circles show the geometries for which we also plot the field distribution in the other panels. \textbf{(b)} Absolute electric field magnitude along the global line when $\Delta / \lambda$ = 0.50. The distance along the line between the white dotted circle (T-junction) and the two yellow points (field antinodes) is the same. \textbf{(c)} Absolute electric field magnitude along the global line when $\Delta / \lambda$ = 0.25. The distance along the line between the white dotted circle (T-junction) and the two yellow points (field nodes) is the same. \textbf{(d)} Absolute electric field magnitude along the global line when $\Delta / \lambda$ = 0.34. All these simulations were performed with Ansys HFSS.}
\label{S2}
\end{figure*}

We simulate here the electric field distribution of a drive signal propagating through a coplanar waveguide that reaches a T-junction and splits into two branches of different lengths. We call such a drive line ``asymmetric'', as opposed to the symmetric global drive line presented in the main text. In particular, we consider the case of a time-harmonic excitation oscillating at $\nu = 10$ GHz corresponding to a wavelength of roughly $\lambda = c / (\sqrt{\epsilon} \nu) = 12$ mm, where $c$ is the speed of light in vacuum and $\epsilon$ is the effective dielectric constant of the waveguide. This is computed as the average between the dielectric constant of the silicon substrate at cryogenic temperatures ($\epsilon_{Si} = 11.45$) and that of the vacuum environment ($\epsilon_{vacuum} = 1$). We further define $\Delta$ as the length difference between the two branches of the drive line, and plot in Fig.~\ref{S2}(a) the magnitude of the electric field at the short end of the structure as a function of $\Delta / \lambda$. Note that, for ease of comparison, we normalize this field magnitude by that computed at the end of the long branch. Interestingly, we see in the figure that the field at the short end of the line varies periodically with $\Delta$ with a periodicity of $\lambda / 2$.

In particular, for $\Delta / \lambda = 0$, both branches have the same length and the asymmetric line reduces to a symmetric one. In such a structure, once the field propagates from the T-junction into the two branches it encounters an open-circuit boundary after it has traveled the same distance on both sides. Here, at the two ends of the waveguide, it is reflected and travels back along the line forming a typical standing wave pattern (see Fig.~1(c) in the main text). As a consequence, the field at the short end of the line has the same intensity as that at the long end.

Let us now consider the case where $\Delta / \lambda = 0.50$, depicted in Fig.~\ref{S2}(b). Here, the left branch of the line is now $\lambda / 2 = 6$ mm longer than the right one and can support two antinodes and two nodes of the field, separated by $\lambda / 2$ from one another. Crucially, the distance between the T-junction and the first antinode matches the length of the short branch on the right. In this configuration, the field antinode enforced at the end of the short branch by the open-circuit termination is created at the same distance from the T-junction as the antinode generated by the standing wave in the long branch. This ensures that the field intensity at the short end of the line is equal to the intensity at any antinode on the long branch, including the one at the end of the branch. This way, the field at the short end of the line has again the same intensity as that at the long end; and a $\Delta / \lambda = 0.50$ asymmetric line effectively behaves as a symmetric line. This is clearly reproduced by the simulation results in Fig.~\ref{S2}(a), where the ratio of field intensities for $\Delta / \lambda = 0.50$ takes the same value of $\simeq 1$ as it does for $\Delta / \lambda = 0$ (symmetric line).

Fig.~\ref{S2}(c) shows the field distribution along an asymmetric drive line with $\Delta / \lambda = 0.25$. The long branch now supports two antinodes and one field node, which is at the same distance from the T-junction as the end of the short branch. As a consequence, a node is also created at the end of this branch and no power is delivered at this point. However, the additional $\lambda / 4$ segment on the long branch acts as a quarter-wavelength transformer and creates a field antinode at the end of the long branch. Accordingly, the ratio of the field intensities shows a minimum at this $\Delta / \lambda$ value, as shown in Fig.~\ref{S2}(a).

Finally, Fig.~\ref{S2}(d) shows the field distribution along an asymmetric line for $\Delta / \lambda = 0.34$. This is an intermediate case between those described above; and indeed the field magnitude at the end of the short branch is now stronger than in the $\Delta / \lambda = 0.25$ case but weaker than in the $\Delta / \lambda = 0.50$ case. It is clear from Fig.~\ref{S2}(a) that the field intensity can be continuously tuned between these two values simply by varying $\Delta$, providing great freedom in designing the coupling to the qubit. To this end, these results have important implications for global qubit driving: since these schemes require equal coupling between the qubits and the global drive line, it is convenient to employ symmetric lines or asymmetric lines with $\Delta / \lambda = 0.50$ in order to have the same drive power delivered at both ends of the line. If this is not possible and the field intensity at the short end is therefore smaller than that at the long end, equal coupling between the qubits and the line can be restored by increasing the capacitance between the line and the qubit at its short end. Alternatively, using a $\Delta / \lambda = 0.25$ line will prevent excitation of the qubit at its short end, regardless of the capacitance between the qubit and the line.

\clearpage

\section{Measurements on a second chip}
\begin{figure*}[t!]
\centering
\includegraphics[width=1.0\textwidth]{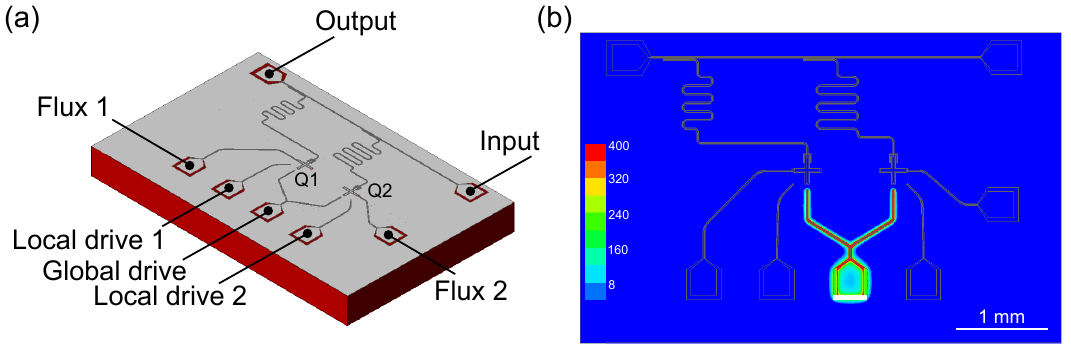}
\caption{\textbf{(a)} Representative device under study. The device hosting Q3 and Q4 is identical to the one shown here. \textbf{(b)} Distribution of the simulated electric field magnitude of a drive signal at $\omega / (2 \pi) = 4.175$ GHz along the global line (arbitrary units). The white area represents the lumped port employed in the simulation to excite the system.}
\label{poc3_fig1}
\end{figure*}

We discuss here results from two devices with nominally identical design parameters on a second chip. One representative device is shown in Fig.~\ref{poc3_fig1}(a) and consists of two X-mon type transmon qubits \cite{Barends2013}, labeled Q1(Q3) and Q2(Q4), with individual flux and drive lines. A global line connects the two qubits and is split, shortly after the launchpad, into two branches of equal length that reach the qubits. All structures are fabricated in aluminum on a high-resistivity silicon substrate. A summary of all relevant device parameters, including capacitances, frequencies, coherence metrics and readout fidelities, is provided in Table~\ref{SI_tab1}, while our complete measurement setup is described further below.

\begin{table*}[t]
\centering
\caption{Device parameters. Values in parentheses denote the frequency at which the parameter is measured ($USS$: upper sweet spot, $LSS$: lower sweet spot). $\alpha$ denotes the qubit anharmonicity, T$_1$ the energy relaxation time and T$_2^*$ the Ramsey dephasing time. F$_{RO}$ is the single-shot assignment fidelity, F$_{RO} = 1 - [P(1|0)+P(0|1)]/2$, measured at the same operating point as the data shown in the figures and without a quantum-limited amplifier. C$_{L(G)}$ is the simulated capacitance between the qubit and the local (global) drive line.}
\begin{tabular}{rcccc}
 & \textrm{Q1} & \textrm{Q2} & \textrm{Q3} & \textrm{Q4} \\

$\omega_{USS}/(2\pi)$ (GHz) & 7.16 & 7.18 & 7.90 & 8.03 \\
$\omega_{LSS}/(2\pi)$ (GHz) & 4.14 & 4.17 & 5.31 & 4.83 \\
$\alpha/(2\pi)$ (MHz)       & $-190$ & $-180$ & $-180$ & $-172$ \\
$\omega_r/(2\pi)$ (GHz)     & 5.505 & 5.278 & 6.436 & 6.214 \\
%$\chi/(2\pi)$ (kHz)         &  (?SS)&   (4.5 GHz)  &  &  \\
T$_1$ ($\mu$s)              & 30$\pm$0.3 (LSS) & 16$\pm$0.2 (LSS) & 38.4$\pm$0.4 (LSS) & 11$\pm$0.2 (USS) \\
T$_2^*$ ($\mu$s)            & 2.9$\pm$0.1 (LSS) & 1.9$\pm$0.1 (LSS) & 24.5$\pm$0.5 (LSS) & 10$\pm$0.2 (USS) \\
F$_{RO}$ (\%)        & 77.1 & 68.6 & 96.3 & - \\
\\
C$_L$ (aF)                & 93.5  & 88.5  & 90.4  & 91.0\\
C$_G$ (aF)                & 109.2 & 109.2 & 103.8 & 103.5 \\
\end{tabular}
\label{SI_tab1}
\end{table*}

We again start our analysis by studying the simulated coupling of the global line to Q1 and Q2. To this end, Fig.~\ref{poc3_fig1}(b) shows the electric field distribution along the global drive line when this is excited with a time-harmonic signal oscillating at $\omega / (2 \pi) = 4.175$ GHz, computed with Ansys HFSS. The field travels from the input port down the waveguide, splits into two branches and is reflected at each end of the drive line, as imposed by the open-circuit boundary condition at those points. Since the two branches have the same length, the power delivered at each end of the line is the same in the simulation, and the Rabi frequency $\theta_i$ of each qubit $i\in\{Q1,Q2\}$ is then fully determined by the coupling capacitance between the global line and the qubit. The drive capacitance values computed via Ansys Q3D are 109.2 aF for both Q1 and Q2, which should lead to $\theta_{Q1} = \theta_{Q2}$ up to the small correction from the qubit parameters discussed below.

\subsection{Simultaneous excitation of two qubits}
\begin{figure*}[]
\centering
\includegraphics[width=1.0\textwidth]{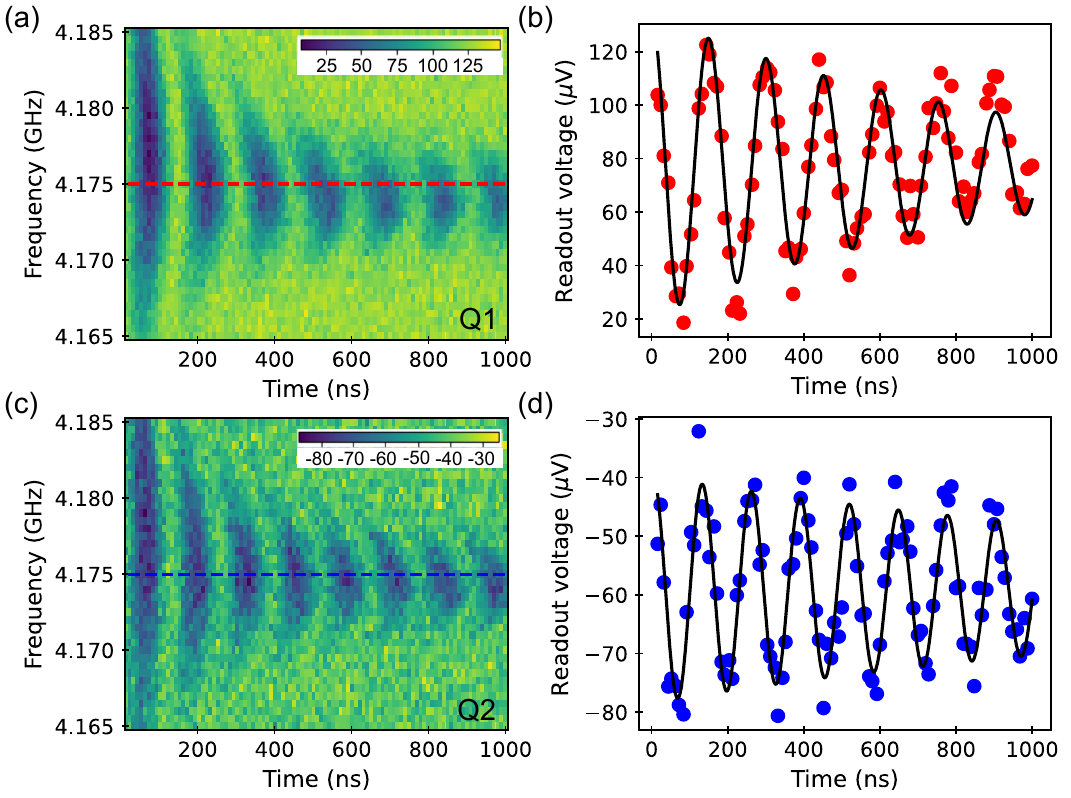}
\caption{Readout voltage (units of $\mu$V) in the rotated IQ plane as a function of the frequency and length of the applied drive pulse to Q1 \textbf{(a)} and Q2 \textbf{(c)}. \textbf{(b)-(d)} Readout voltage oscillations at the drive frequency marked respectively in (a) and (c). Points represent the experimental data, while the black solid line is the fit to the data.}
\label{poc3_fig2}
\end{figure*}

To validate the model, we measure the Rabi frequencies of both qubits driven through the global line. Each qubit is first tuned near its minimum frequency, with flux biases calibrated so that Q1 and Q2 both resonate at 4.175 GHz. We then apply a fixed-amplitude drive pulse of variable length and frequency to the global line and read out the resulting qubit populations via multiplexed dispersive measurement. Figures~\ref{poc3_fig2}(a) and~\ref{poc3_fig2}(c) show the downconverted readout voltages, which track the qubit populations. The periodic modulation visible in both panels is consistent with Rabi oscillations of Q1 and Q2 driven by the shared global tone.

We fit a decaying cosine function to the time-domain data highlighted in Fig.~\ref{poc3_fig2}(b) and~\ref{poc3_fig2}(d), yielding Rabi frequencies $\theta_{Q1} = 6.62$ MHz and $\theta_{Q2} = 7.76$ MHz for Q1 and Q2, respectively. The 15\% difference ($\theta_{Q1}/\theta_{Q2} = 0.85$) is not predicted by the simulated drive capacitances, and it is not explained by the qubits themselves. For a transmon driven through a capacitance $C$, the Rabi frequency scales as $\theta \propto C V$, where $V$ is the drive voltage at the coupling point. With the capacitances of Table~\ref{SI_tab1}, this leads to $\theta_{Q1}/\theta_{Q2} \approx$ $1.05$, i.e. a 3\% difference of the opposite sign assuming the voltage is the same for both qubits. The remaining $\approx 12\%$ must originate in the voltage delivered to the two coupling points or in the effective coupling capacitances. We expect the voltage at the qubits to be the same, as discussed in Section VI above. We therefore identify a mismatch between the simulated and effective capacitances as the root cause behind the different Rabi couplings. This discrepancy likely arises from the Q3D extraction that describes the bare chip but omits the sample holder, printed-circuit board, wire bonds and lid, which modify the field distribution near the open-ended branches and can do so differently for the two branches, whose on-chip surroundings differ (Fig.~\ref{poc3_fig1}(a)). Considering all these effects requires a full-package electromagnetic model, which is beyond the present work. In spite of this, we stress that the data shown in Fig.~\ref{poc3_fig2} were acquired using multiplexed readout, i.e. both qubits were measured simultaneously after their interaction with the drive signal. This demonstrates the simultaneous excitation of the qubits using a single shared drive tone, and further confirms the conclusions presented in the main text.

\subsection{Benchmarking the global line against a local line}
\begin{figure*}[]
\centering
\includegraphics[width=1.0\textwidth]{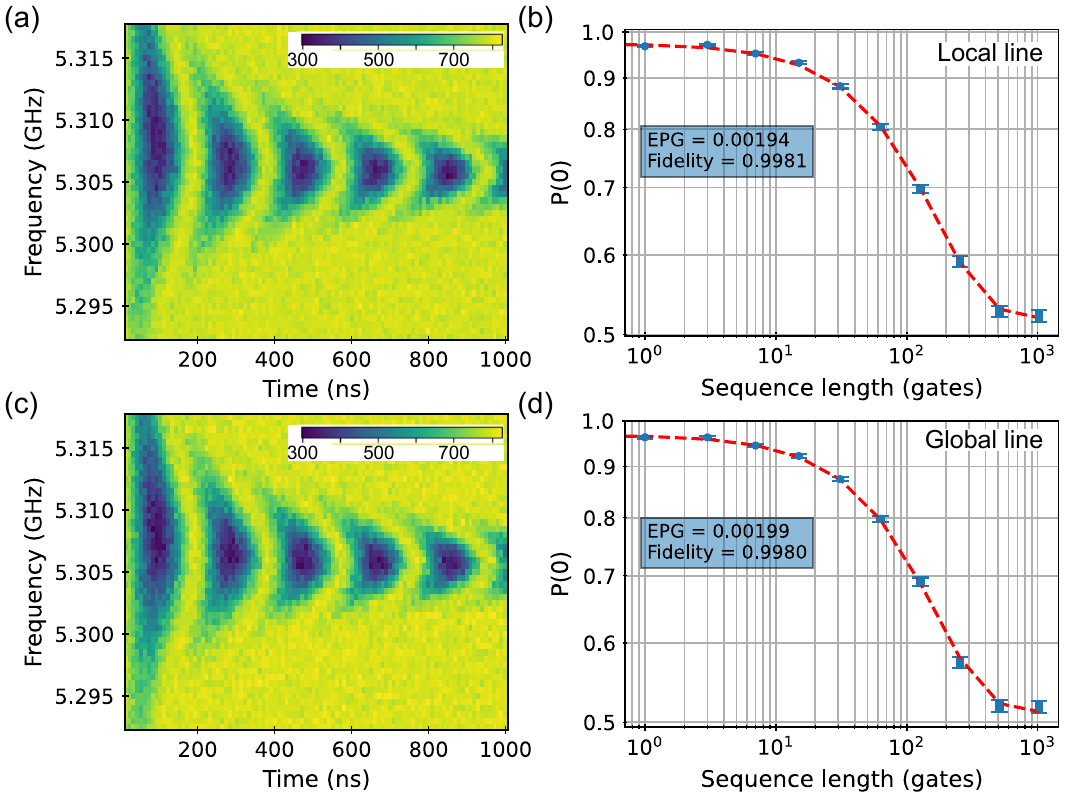}
\caption{Rabi oscillations between Q3 and its local \textbf{(a)} and global \textbf{(c)} drive line (units of $\mu$V). Results of a randomized benchmarking experiment performed on Q3 through the local \textbf{(b)} and global \textbf{(d)} drive line. Blue points represent data with error bars, while the red dashed lines are the fits to the data.}
\label{poc3_fig3}
\end{figure*}

As for the main chip, we now use RB to compare the gate performance of the shared line against a local drive line. We focus on Q3, the qubit with the highest readout fidelity and coherence on the chip (Table~\ref{SI_tab1}), tuned to its minimum frequency near 5.31 GHz. Time-Rabi experiments performed through the local and global lines are shown in Figs.~\ref{poc3_fig3}(a) and~\ref{poc3_fig3}(c); both reveal the chevron pattern characteristic of resonant driving. The local-line drive amplitude is chosen to match the Rabi frequency obtained through the global line, equalizing the single-qubit gate times on the two channels and enabling comparison of the two via randomized benchmarking.

After calibrating the drive tones with a DRAG optimization, we run the benchmarking sequence first through the local line and then through the global line, with results shown in Figs.~\ref{poc3_fig3}(b) and~\ref{poc3_fig3}(d). In both cases, the probability of recovering $\ket{0}$ decays with the sequence length, which is increased from 1 to 1024 Clifford gates. Exponential fits (red dashed lines) yield errors per gate (EPGs) of $1.94 \times 10^{-3}$ for the local line and $1.99 \times 10^{-3}$ for the global line, corresponding to single-qubit gate fidelities of 99.81\% and 99.80\%, respectively. The two channels are thus indistinguishable within measurement precision, demonstrating that the shared drive imposes no detectable cost on gate performance for a single qubit.

\subsection{Setup description}
\begin{figure*}[h]
\includegraphics{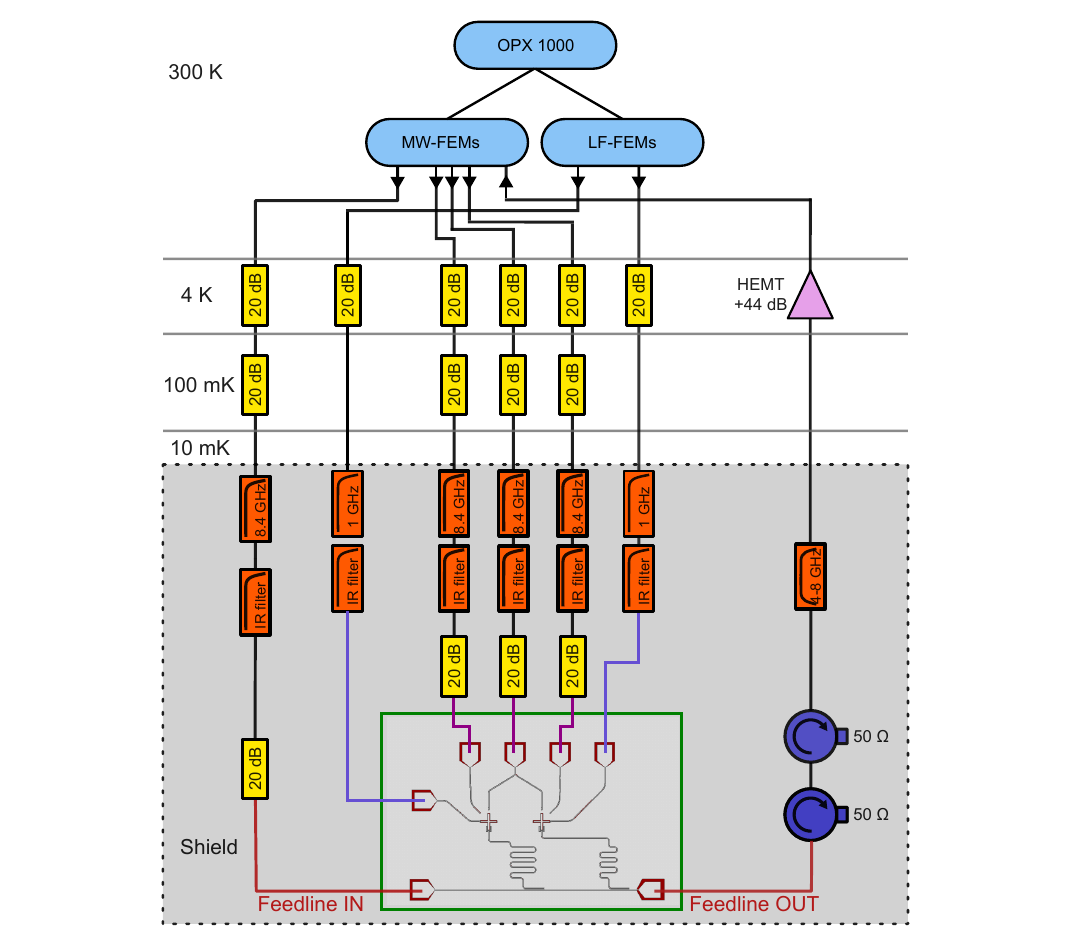}
\caption{The measurement setup. The sample is marked with green for clarity. The arrows near each FEM mark the direction of the signal flow.}
\label{S1}
\end{figure*}

The diagram of the setup inside the dilution refrigerator used for the measurements is shown in Fig.~\ref{S1}.
The sample was mounted on a commercial Quantum Machines QCage.64 holder and enclosed in a shield consisting of an outer $\mu$-metal layer and an inner aluminum surface. Attenuators were placed at several stages, providing 60 dB attenuation on the readout and drive lines and 20 dB on the flux lines. The readout and drive lines include an 8.4 GHz low-pass filter and an Eccosorb (IR) filter, while the flux lines use 1 GHz low-pass and Eccosorb filters. The readout signal from a Quantum Machines OPX1000 microwave front-end module (MW-FEM), after passing through the sample feedline, travels through two circulators, a 4–8 GHz band-pass filter, and a +44 dB high-electron-mobility-transistor (HEMT) amplifier before returning to the same MW-FEM input channel, where it is digitized and demodulated internally. We use the low-frequency front end module (LF-FEM) to bias the flux lines up to 0.5 V.

\bibliographystyle{IEEEtran}
\bibliography{references_v4}

\EOD